\documentclass[preprint,times,12pt]{elsarticle}

\usepackage{amssymb}
\usepackage{amsmath}
\usepackage{amsthm}
\usepackage{url}
\usepackage{listings}
\usepackage{subcaption}

\journal{Computer Physics Communications}

\begin{document}

\begin{frontmatter}



\title{FreeGSNKE-JAX: A differentiable framework for free-boundary plasma equilibrium calculations on CPUs and GPUs} 


\author[hartree]{Ubaid Ali Qadri \corref{cor1}} 
\cortext[cor1]{Email address: ubaid.qadri@stfc.ac.uk}
\author[ukaea]{Nicola Amorisco}
\author[ukaea]{George K. Holt}
\author[ukaea]{Kamran Pentland}
\author[hartree]{Adriano Agnello}

\affiliation[hartree]{organization={The Hartree Centre, STFC Daresbury Laboratory},
            addressline={Sci-Tech Daresbury}, 
            city={Warrington},
            postcode={WA4 4AD}, 
            state={Cheshire},
            country={UK}}
\affiliation[ukaea]{organization={UK Atomic Energy Authority},
            addressline={Culham Centre for Fusion Energy}, 
            city={Abingdon},
            postcode={OX14 3DB}, 
            state={Oxfordshire},
            country={UK}}

\begin{abstract} Free-boundary Grad--Shafranov equilibrium calculations underpin many aspects of tokamak design, equilibrium reconstruction, plasma control, and scenario development. We present \textsc{FreeGSNKE-JAX}, a differentiable and hardware-accelerated implementation of static and time-evolving free-boundary equilibrium calculations built on the open-source \textsc{FreeGSNKE} framework. The plasma equilibrium and circuit equations are formulated as JAX-compatible nonlinear residual operators, enabling automatic differentiation, just-in-time compilation, and efficient execution on CPUs and GPUs. Differentiable Newton-type solvers are implemented using custom derivatives defined through the implicit function theorem, while matrix-free adjoint methods based on vector--Jacobian products provide efficient evaluation of Jacobians and sensitivities. The framework is validated against analytic solutions, equilibrium reconstructions of past MAST-U shots, and previous \textsc{\textsc{FreeGSNKE}} solutions, with gradients verified using Taylor-series convergence tests. We further demonstrate large-scale GPU-accelerated ensemble equilibrium calculations together with gradient-based optimisation and inverse-design studies of static and time-evolving plasma equilibria. 
\end{abstract}




\end{frontmatter}



\section{Introduction} 
\label{intro} 
The equilibrium magnetic configuration of an axisymmetric tokamak is described by the Grad--Shafranov (GS) equation, which expresses the balance between plasma pressure and electromagnetic forces. Free-boundary solutions of the GS equation play a central role in equilibrium reconstruction, machine design, plasma control, pulse design, and integrated modelling. A wide range of numerical tools have been developed for these applications, including \textsc{EFIT} and \textsc{EFIT++} \cite{lao1985,appel2006}, \textsc{FreeGS} \cite{freegs}, \textsc{FIESTA} \cite{Cunningham2013}, \textsc{NICE} \cite{faugeras2020}, \textsc{CEDRES++} \cite{heumann2015}, \textsc{FEQIS} \cite{fable2025}, \textsc{NSFsim} \cite{clark2025nsfsim}, and other finite difference and finite element solvers \cite{blum1989,jeon2015,serino2025}. 

Many practical applications require the equilibrium to evolve self-consistently with active coil and passive conductor currents. This has motivated the development of dynamic free-boundary equilibrium solvers such as \textsc{DINA} \cite{khayrutdinov1993}, \textsc{SPIDER} \cite{ivanov2009}, \textsc{CREATE-NL+} \cite{albanese2015}, \textsc{NICE} \cite{gros2025}, \textsc{TokaMaker} \cite{hansen2024tokamaker}, \textsc{FGE} \cite{heiss2026}, and the \textsc{FreeGSNKE} framework \cite{amorisco2024,pentland2026}. Such tools provide the foundation for scenario planning, controller development and closed-loop plasma simulations \cite{welander2019}. At the same time, there is growing interest in optimisation-driven workflows for fusion applications. Examples include equilibrium shape optimisation, pulse optimisation, parameter estimation, uncertainty quantification and model-based control \cite{blum2019}. These applications rely on sensitivities of quantities of interest with respect to machine, profile and actuator parameters. Existing equilibrium solvers typically provide the derivative information required for Newton-type nonlinear solves, but derivatives of application-specific objectives often require additional analytical derivations and implementation effort. 

Recent advances in differentiable programming and automatic differentiation (AD) offer an alternative approach, enabling sensitivities to be obtained directly from computational models while maintaining consistency with the underlying governing equations. Among the emerging software ecosystems supporting this paradigm, JAX \cite{jax2018} provides AD, just-in-time (JIT) compilation, and hardware acceleration within a unified programming environment.

The use of JAX and differentiable programming has expanded rapidly across the computational sciences, enabling differentiable simulation frameworks for applications ranging from molecular dynamics and rigid-body dynamics to computational fluid dynamics and PDE-constrained optimisation \cite{schoenholz2020jaxmd,freeman2021brax,kochkov2021cfd,bezgin2022jaxfluids}. By providing exact sensitivities and adjoint information directly from numerical models, AD has reduced the effort required to develop optimisation, inference, and machine-learning workflows. Similar developments are now emerging in fusion modelling, including \textsc{TORAX} \cite{torax2024} for differentiable transport simulations, \textsc{DESC} \cite{dudt2020desc} for stellarator optimisation, and MEQ-JAX \cite{meq_jax_gitlab}, a JAX implementation of the \textsc{FGE} solver in the \textsc{MEQ} equilibrium suite. While MEQ-JAX demonstrates the application of JAX to time-evolving equilibrium calculations, its current implementation focuses on the \textsc{FGE} formulation and relies on the original MATLAB/Octave-based infrastructure for initialization and static equilibrium calculations.

In this work, we present \textsc{FreeGSNKE-JAX}, a differentiable free-boundary Grad--Shafranov solver that forms part of the open-source FreeGSNKE ecosystem \cite{amorisco2024,pentland2026} and extends its equilibrium and plasma–structure circuit models with differentiable computation. \textsc{FreeGSNKE-JAX} reformulates both static and time-evolving equilibrium calculations in terms of JAX-compatible residual operators, unifying AD, Jacobian assembly, matrix-free Newton--Krylov (NK) methods \cite{knoll2004}, implicit differentiation of converged nonlinear solves, and adjoint sensitivity analysis within a single framework. We validate the implementation against analytic solutions, EFIT++ reconstructions, and the native \textsc{FreeGSNKE} solver, demonstrating agreement in both equilibrium solutions and derivative calculations. Finally, we show how \textsc{FreeGSNKE-JAX} enables efficient high-throughput equilibrium evaluation, sensitivity analysis, and gradient-based optimisation of both static and dynamic plasma scenarios. The code is freely available as part of the \textsc{FreeGSNKE} project at \url{https://github.com/FusionComputingLab/freegsnke/tree/freegsnke-jax}.

\section{Mathematical formulation} 
\label{sec:formulation} 
\textsc{FreeGSNKE-JAX} follows the free-boundary equilibrium formulation of \textsc{FreeGSNKE} \cite{amorisco2024}, coupling the plasma equilibrium to active poloidal-field coils and passive conducting structures. The model assumes toroidal axisymmetry, ideal MHD force balance, quasi-static evolution through a sequence of equilibria and a lumped-parameter representation of the plasma.

\subsection{Continuous free-boundary equilibrium equations}
Let $\psi(r,z)$ denote the poloidal magnetic flux in cylindrical
coordinates $(r,z,\phi)$, where $r$ and $z$ are the radial and vertical
coordinates and $\phi$ is the toroidal angle. The total flux is
decomposed as
\begin{equation}
\psi(r,z)
=
\psi_p(r,z)
+
\psi_m(r,z),
\label{eq:flux_split}
\end{equation}
where $\psi_p$ and $\psi_m$ are the plasma and conductor contributions, respectively.
Within the plasma domain $\Omega_p$, $\psi_p$
satisfies the GS equation
\begin{equation}
\Delta^* \psi_p
=
-\mu_0 r J_p,
\label{eq:gs}
\end{equation}
where
\begin{equation}
\Delta^*
=
\frac{\partial^2}{\partial r^2}
-
\frac{1}{r}
\frac{\partial}{\partial r}
+
\frac{\partial^2}{\partial z^2}
\end{equation}
is the linear elliptic GS operator,
$\mu_0$ is the permeability of free space, and
$J_p(r,z)$ is the toroidal plasma current density. Outside the plasma domain, $J_p$ is zero.

The conductor contribution to the magnetic flux is obtained through 
\begin{equation}
\psi_m(r,z)
=
\int_\Omega
G(r,z;r',z')
J_m(r',z')
\,dr' dz',
\label{eq:green_flux}
\end{equation}
where $G(r,z;r',z')$ denotes the Green's function associated with the
GS operator and the conductor current density $J_m$ is represented as
\begin{equation} 
J_m(r,z) = \sum_{i=1}^{N_m} I_i \delta(r-r_i,z-z_i), 
\label{eq:jmetal} 
\end{equation} 
where $I_i$ is the current flowing through a conductor located at $(r_i,z_i)$ and the total number of conductors is $N_m$.

The far-field boundary condition
\begin{equation}
\psi \rightarrow 0
\qquad
\text{as}
\qquad
\|(r,z)\|
\rightarrow \infty
\end{equation}
is assumed throughout.

\subsection{Plasma current density models}
The plasma current density is determined by the pressure profile
$p(\psi)$ and poloidal current function
$f(\psi)=rB_\phi$, where $B_\phi$ is the toroidal magnetic field. In
terms of the normalised flux

\begin{equation}
\psi_n
=
\frac{\psi-\psi_a}{\psi_b-\psi_a},
\end{equation}

where $\psi_a$ and $\psi_b$ denote the
flux values at the magnetic axis and plasma boundary, respectively, the plasma current density can be written as

\begin{equation}
J_p(r,z)
=
\lambda
\left[
\frac{r}{r_0}p'(\psi_n)
+
\frac{r_0}{r}
\frac{1}{\mu_0}
ff'(\psi_n)
\right],
\label{eq:jplasma}
\end{equation}

where $r_0$ is a reference major radius, 
and $\lambda$ is a scaling parameter to be evaluated such that the total
plasma current

\begin{equation}
I_p
=
\int_{\Omega_p}
J_p(r,z)\,dr\,dz
\label{eq:Ip_cont}
\end{equation}

matches a prescribed value.

The functions $p'(\psi_n)$ and $ff'(\psi_n)$ are parametrized by a vector of profile shape parameters $\theta_p$. \textsc{FreeGSNKE-JAX} separates the equilibrium solver from the profile parametrization, allowing multiple current-density models to be used within a common framework.
In this paper, we show results for two of these models.

The first model, proposed by Luxon \& Brown \cite{luxon1982}, uses functions of the form
\begin{eqnarray}
p'(\psi_n)&=\beta_0 \left(
1-\psi_n^{\alpha_m}
\right)^{\alpha_n}, \\
ff'(\psi_n)&=(1-\beta_0) \left(
1-\psi_n^{\alpha_m}
\right)^{\alpha_n}
\end{eqnarray}
with a profile parameter vector $\theta_p=[\beta_0,\alpha_m,\alpha_n]^T.$

The second model, proposed by Lao \cite{lao1985}, and used in \textsc{EFIT++}
\cite{appel2006}, uses functions of the form

\begin{eqnarray}
p'(\psi_n)
=
\sum_{i=0}^{n_{\alpha}-1}
\alpha_i \psi_n^i
-
\hat{\alpha}
\psi_n^{n_\alpha}
\sum_{i=0}^{n_{\alpha}-1}\alpha_i, \\
ff'(\psi_n)
=
\sum_{i=0}^{n_\beta-1}
\beta_i \psi_n^i
-
\hat{\beta}
\psi_n^{n_\beta}
\sum_{i=0}^{n_\beta-1}\beta_i.
\end{eqnarray}

with a profile parameter vector $\theta_p=[\alpha_0,\ldots,\alpha_{n_\alpha-1},
\beta_0,\ldots,\beta_{n_\beta-1}]^T.$  
The coefficients $\hat{\alpha },\hat{\beta }\in \{0,1\}$ are binary flags that optionally enforce vanishing boundary gradients \(p^{\prime }(1)=0\) and \(ff^{\prime }(1)=0\) at \(\psi _{n}=1\).

\subsection{Spatial discretisation} 
The equilibrium equations are discretised on a uniform Cartesian grid covering the rectangular computational domain $\Omega=[r_{\min},r_{\max}] \times [z_{\min},z_{\max}]$ with $N_g = N_r \times N_z$ grid points and uniform grid spacings \(\Delta r\) and \(\Delta z\). The discrete poloidal-flux vector $\boldsymbol{\psi}\in\mathbb{R}^{N_g}$ and plasma-cell current vector $\mathbf I_y\in\mathbb{R}^{N_g}$ are represented on the full grid, with each entry corresponding to a grid cell. 
The discrete plasma-current vector is obtained from the equilibrium solution through \begin{equation} \mathbf I_y = \mathbf{J}_p\!\left( \boldsymbol{\psi}, \boldsymbol{\theta}_p, I_p \right) \Delta r \Delta z, \label{eq:Iy_operator} \end{equation} where $\mathbf{J}_p $ denotes the nonlinear current-density operator and \(\boldsymbol{\theta}_p\) is the vector of profile parameters defining the plasma current-density model. 
The total plasma current is approximated by \begin{equation} I_p=\sum_{k=1}^{N_g} I_{y,k}, \label{eq:Ip_disc} \end{equation} where $I_{y,k}$ is the current flowing through the $k$th grid cell.

\subsection{Circuit equations}
\label{sec:circ_eq}
The plasma is electromagnetically coupled to active poloidal-field (PF) coils and passive conducting structures. Following Amorisco \emph{et al.} \cite{amorisco2024}, the passive-conductor subsystem is projected onto a reduced resistive normal-mode basis as described in detail in \ref{app:modal_reduction}. The resulting reduced current vector $\mathbf I_d \in \mathbb{R}^{N_d}$ contains the active-coil currents together with a reduced set of passive-conductor mode amplitudes. The corresponding circuit equations are 
\begin{align} 
\mathbf M_{dd}\dot{\mathbf I}_d + \mathbf M_{dy}\dot{\mathbf I}_y + \mathbf I_d &= \mathbf V_d, \label{eq:reduced_conductor_eq} \\ 
\mathbf M_{py}\dot{\mathbf I}_y + \mathbf M_{pd}\dot{\mathbf I}_d + I_p &= 0, \label{eq:reduced_plasma_eq} 
\end{align} 
where $\mathbf V_d$ contains the applied active-coil voltages $\mathbf V_{act}$. The matrices $\mathbf M_{dd}$ and $\mathbf M_{dy}$ are obtained by projection of the full conductor circuit equations onto the active-coil and retained passive-mode subspaces, as described in \ref{app:modal_reduction}. The plasma-current vector $\mathbf I_y$ is not evolved as an independent state variable, but is reconstructed from the equilibrium solution according to Eq.~\eqref{eq:Iy_operator}. The matrices $\mathbf M_{py}$ and $\mathbf M_{pd}$ are normalized by the effective plasma resistance $R_p$ depend on $\mathbf I_y$ and on the plasma resistivity $\rho_p(t)$. 

The dynamical state is therefore fully described by $(\mathbf I_d,I_p)$, with equilibrium coupling entering through the dependence of $\mathbf I_y$ on $\boldsymbol{\psi}$. In the present work, the profile parameters $\boldsymbol{\theta}_p(t)$ and plasma resistivity $\rho_p(t)$ are treated as prescribed inputs.

\subsection{Forward problems} 
The governing equations define two forward problems. 
\paragraph{Static forward problem} 
Given profile parameters $\theta_p$, a prescribed plasma current $I_p$, and conductor currents $\mathbf I_m$, determine the equilibrium flux distribution $\boldsymbol{\psi}$ and plasma boundary $\Omega_p$ satisfying the discretised free-boundary GS equation. 

\paragraph{Time-evolving forward problem} Given time-dependent profile parameters $\theta_p(t)$, plasma resistivity $\rho_p(t)$, applied coil voltages $\mathbf V_{\mathrm{act}}(t)$, and an initial equilibrium, determine the evolution of $\boldsymbol{\psi}(t)$, $\mathbf I_m(t)$, $I_p(t)$, and $\Omega_p(t)$ satisfying the coupled equilibrium and circuit equations. 

A central objective of \textsc{FreeGSNKE-JAX} is the differentiable solution of both forward problems. AD provides sensitivities of the plasma state with respect to profile parameters, conductor currents, and applied voltages, enabling sensitivity analysis, gradient-based optimisation, and plasma-control applications.

\section{Numerical methods} 
The governing equations presented in the previous section define a set of coupled nonlinear equations for the plasma equilibrium, plasma current, and reduced conductor currents. Both the static and time-evolving forward problems are now reformulated as nonlinear root-finding problems and solved using Newton-type methods.

\subsection{Static equilibrium residual}

For prescribed profile parameters $\theta_p$, total plasma current
$I_p$, and metal currents $\mathbf I_m$ producing a flux $\boldsymbol{\psi}_m$, the unknown state is the discrete
plasma-generated flux vector $\boldsymbol{\psi}_p\in\mathbb{R}^{N_g}$,
containing the values of the plasma flux at all grid points.
The static forward problem is
reformulated as the nonlinear root-finding problem

\begin{equation}
\mathbf F_{\mathrm{GS}}
(
\boldsymbol{\psi}_p;
\theta_p,
I_p,
\mathbf I_m
) \equiv 
\boldsymbol{\psi}_p
-
\boldsymbol{\tilde \psi}
=
\mathbf{0},
\label{eq:f_gs}
\end{equation}
where $\boldsymbol{\tilde \psi}$ is a trial flux that satisfies
\begin{equation}
\mathbf{A}\boldsymbol{\tilde \psi}
=
-\mu_0
\mathbf{R}
\,
\mathbf{J}_p
\!\left(
\boldsymbol{\psi}_p+\boldsymbol{\psi}_m,
\theta_p,
I_p
\right).
\label{eq:dstsolve}
\end{equation}
Here, $\mathbf J_p$ denotes the discrete current-density mapping introduced previously. The matrix $\mathbf{A}$ represents the sparse finite-difference discretisation of
the GS operator and $\mathbf{R}$ is the diagonal matrix
containing the radial coordinates of the points in the computational domain.
Since the computational domain is finite, the far-field condition $\psi\rightarrow 0$ is replaced by Dirichlet boundary values obtained from Green's-function evaluations of $\mathbf J_p$. This boundary evaluation can be viewed as an additional linear operator acting on $\mathbf J_p$ and is incorporated directly into the right-hand side of Eq.~\eqref{eq:dstsolve}.

Equation~\eqref{eq:dstsolve} is a Poisson-type problem with Dirichlet boundary conditions and is solved using a fast discrete sine transform (DST) method. The DST diagonalises the finite-difference operator in the vertical direction, reducing the two-dimensional GS problem to a set of independent tridiagonal systems in the radial direction, which can be efficiently solved. The solution is then reconstructed using the inverse transform. This avoids explicit matrix factorisation and provides an efficient evaluation of the nonlinear residual.

Residual evaluation requires identification of the plasma boundary and construction of the corresponding plasma-current vector. Following the approach adopted in \textsc{FreeGS} and \textsc{FreeGSNKE} \cite{freegs,amorisco2024}, magnetic critical points are first identified, the plasma boundary is then determined, the plasma-current vector is evaluated, and finally Eq.~\eqref{eq:dstsolve} is solved using the DST-based elliptic solver.

To identify the plasma domain, local minima of $|\nabla\psi|^2$ are located and refined using a Newton iteration, then classified as O-points or X-points using the Hessian determinant. The primary magnetic axis and separatrix flux are determined from the resulting critical points, with spurious X-points removed through a monotonicity test. A connected plasma region is subsequently obtained by a flood-fill algorithm initiated at the magnetic axis and restricted to $\psi_n<1$. Additional geometric constraints are applied for diverted configurations, while intersections with the limiter geometry are used to identify limited plasmas and determine the effective plasma boundary.

\subsection{Time-evolving residual}

The unknown state of the
time-evolving problem is the vector $ \mathbf x = [\boldsymbol{\psi}_p , \mathbf I_d , I_p]^T$. Applying a first-order backward Euler discretisation with timestep
$\Delta t=t_{n+1}-t_n$ to Eqs.~\eqref{eq:reduced_conductor_eq} and \eqref{eq:reduced_plasma_eq} yields the nonlinear conductor residual

\begin{align} 
\mathbf F_d = & \; \mathbf M_{dd} \left( \mathbf I_d^{n+1} - \mathbf I_d^{n} \right) \nonumber\\ & + \mathbf M_{dy} \left( \mathbf I_y^{n+1} - \mathbf I_y^{n} \right) + \Delta t\,\mathbf I_d^{n+1} - \Delta t\,\mathbf V_d^{n+1}, \label{eq:dynamic_conductor_residual} 
\end{align} 
and the plasma-current residual 
\begin{align} 
F_p = & \; \mathbf M_{py}^{n+1} \left( \mathbf I_y^{n+1} - \mathbf I_y^{n} \right) \nonumber\\ & + \mathbf M_{pd}^{n+1} \left( \mathbf I_d^{n+1} - \mathbf I_d^{n} \right) + \Delta t\,I_p^{n+1}. \label{eq:dynamic_plasma_residual} 
\end{align}
The nonlinear dependence of the circuit equations on the equilibrium enters through \eqref{eq:Iy_operator}. Together with the equilibrium residual
Eq.~\eqref{eq:f_gs}, the circuit residuals Eqs.~\eqref{eq:dynamic_conductor_residual} and \eqref{eq:dynamic_plasma_residual} define the nonlinear time-evolving forward problem.

\subsubsection{Monolithic formulation}
The most direct approach solves simultaneously for the plasma flux, plasma current, and conductor currents, constructing the residual as
\begin{equation}
\mathbf F_{\mathrm{full}}
=
\begin{bmatrix}
\mathbf F_{\mathrm{GS}}
\left(
\boldsymbol{\psi}_p,
\theta_p,
I_p,
\mathbf I_m(\mathbf I_d)
\right)
\\[2mm]
\mathbf F_d
\\[1mm]
F_p
\end{bmatrix}
=
\mathbf 0,
\label{eq:full_residual}
\end{equation}
with unknown state vector
\begin{equation}
\mathbf x_{\mathrm{full}}
=
\begin{bmatrix}
\boldsymbol{\psi}_p\\
\mathbf I_d\\
I_p
\end{bmatrix} \in \mathbb{R}^{N_g+N_d+1}.
\end{equation}

\subsubsection{Reduced formulation}
\label{sec:reduced_formulation}
An alternative approach eliminates the equilibrium variables from the
nonlinear system. For fixed values of $(\mathbf I_d,I_p)$, the static
equilibrium problem

\begin{equation}
\mathbf F_{\mathrm{GS}}
\left(
\boldsymbol{\psi}_p,
\theta_p,
I_p,
\mathbf I_m (\mathbf I_d)
\right)
=
\mathbf 0
\end{equation}

is solved to obtain the equilibrium solution operator

\begin{equation}
\boldsymbol{\psi}_p = \boldsymbol{\Phi} \left( \mathbf I_d, I_p \right).
\label{eq:equilibrium_operator}
\end{equation}

Using $\boldsymbol{\psi_p}$ and $I_m(\mathbf I_d)$ to evaluate the plasma current vector $\mathbf I_y$ and then substituting that into Eq. ~\eqref{eq:dynamic_plasma_residual} yields the reduced nonlinear residual
\begin{equation}
\mathbf F_{\mathrm{red}}
=
\begin{bmatrix}
\mathbf F_d\\
F_p
\end{bmatrix}
=
\mathbf 0,
\label{eq:reduced_residual}
\end{equation}

with unknown state vector

\begin{equation}
\mathbf x_{\mathrm {red}}
=
\begin{bmatrix}
\mathbf I_d\\
I_p
\end{bmatrix} \in \mathbb{R}^{N_d + 1}.
\end{equation}

The reduced system corresponds to a nonlinear Schur-complement reduction of the monolithic formulation. The dimension of the nonlinear system is reduced, at the expense of a GS solve whenever the residual is evaluated.

\subsection{Newton and Jacobian-free Newton--Krylov methods} 
Both the static and dynamic residual equations are solved using Newton-type iterations. Given a nonlinear residual $\mathbf F(\mathbf{z})$, the Newton update is obtained by solving 
\begin{equation} 
\mathbf J(\mathbf z_k)\delta \mathbf z_k = -\mathbf F(\mathbf z_k), 
\label{eq:newton} 
\end{equation} 
where 
\begin{equation} 
\mathbf J(\mathbf z_k) = \left.\frac{\partial \mathbf F}{\partial \mathbf z}\right|_{\mathbf z=\mathbf z_k} 
\end{equation}
is the Jacobian evaluated at the current iterate $\mathbf z_k$. The solution is then updated according to 
\begin{equation} 
\mathbf z_{k+1} = \mathbf z_k+\delta \mathbf z_k . 
\end{equation}
For the static GS residual, when finite element methods and a weak formulation are used, explicit expressions for this Jacobian matrix can be derived using careful application of shape calculus and the chain rule \cite{blum1989,heumann2015,albanese2015,serino2025}. When finite difference methods are used, it is possible to use analytic approximations to the Jacobian, based on simplifying assumptions for the plasma geometry \cite{heiss2026}. To avoid having to assemble a Jacobian, several finite-difference solvers \cite{heiss2026,amorisco2024} use Jacobian-free Newton-Krylov (JFNK) methods \cite{knoll2004} that use only Jacobian-vector products (JVPs) relying on a finite difference approximation of the true Jacobian. These have been shown to be robust and reliable in practical tokamak applications \cite{heiss2026} that need the solution of the forward GS problem. 

\textsc{FreeGSNKE-JAX} supports both full Newton and JFNK solution strategies. Unlike previous finite-difference solvers, however, the Jacobian does not need to be approximated analytically or through finite differences. Since the residual evaluation is implemented entirely in JAX, exact Jacobians and JVPs are obtained through AD. Forward-mode AD is used to construct matrix-free JVPs, while full Jacobian matrices may be assembled when required. This enables robust Newton-based solution methods while retaining the flexibility of a finite-difference discretisation.

\subsection{Linearisation and stability analysis} 
The residual formulation also provides a natural route to linearised models of the coupled equilibrium-circuit dynamics. Such models provide an efficient framework for stability analysis, controller design, and sensitivity studies when the plasma state remains close to an equilibrium. If we let $\mathbf x = [\mathbf I_d, I_p]^T$ denote the reduced state vector, and let $\mathbf u = [\mathbf V_{\mathrm{act}}, \theta_p, \rho_p]^T$ collect the prescribed inputs, linearisation about an equilibrium state $\mathbf x_0$ yields a system of the form 
\begin{equation} 
\mathbf M \delta\dot{\mathbf x} + \delta\mathbf x = \mathbf B \delta\mathbf u, 
\label{eq:linearised_continuous} 
\end{equation} where $\mathbf M$ contains both the direct inductive couplings and the additional equilibrium-response terms arising from the dependence of the plasma-current distribution $\mathbf I_y$ on $(\mathbf I_d,I_p)$. The matrix $\mathbf B$ describes the response to perturbations in the applied voltages, profile parameters, and plasma resistivity.  The eigenvalues of the matrix $\mathbf M$, $\mu_{\mathbf M,i}$, determine the linear growth rates of the system, $\lambda_i$, through the relationship

\begin{equation}
\lambda_i = -\frac{1}{\mu_{\mathbf M,i}}. 
\label{eq:growthrate_M} 
\end{equation}

Existing approaches \cite{heiss2026,albanese2015} use manually derived linearizations to assemble these matrices. Applying a backward-Euler discretisation to Eq.~\eqref{eq:linearised_continuous} gives \begin{equation} (\mathbf M+\Delta t\,\mathbf I)\, \delta\mathbf x^{n+1} - \mathbf M\, \delta\mathbf x^{n} = \Delta t\,\mathbf B\, \delta\mathbf u^{n+1}, 
\label{eq:linear_discrete_analytical}
\end{equation} 
In \textsc{FreeGSNKE-JAX}, the same information is obtained automatically from the Jacobians of the discretised residual. For the backward-Euler residual 
\begin{equation} 
\mathbf F_{\mathrm{red}} \left( \mathbf x^{n+1}, \mathbf x^{n}, \mathbf u^{n+1} \right) = \mathbf 0, 
\end{equation} 
linearisation about a base equilibrium state $\mathbf x_0$ gives 
\begin{equation} 
\left. \frac{\partial \mathbf F_{\mathrm{red}}} {\partial \mathbf x^{n+1}} \right|_{0} \delta \mathbf x^{n+1} + \left. \frac{\partial \mathbf F_{\mathrm{red}}} {\partial \mathbf x^{n}} \right|_{0} \delta \mathbf x^{n} + \left. \frac{\partial \mathbf F_{\mathrm{red}}} {\partial \mathbf u^{n+1}} \right|_{0} \delta \mathbf u^{n+1} = \mathbf 0 . 
\label{eq:linear_discrete_automatic} 
\end{equation} 
Comparing \eqref{eq:linear_discrete_analytical} and \eqref{eq:linear_discrete_automatic}, we get

\begin{equation} 
\mathbf J_{n+1} = \left. \frac{\partial \mathbf F_{\mathrm{red}}} {\partial \mathbf x^{n+1}} \right|_0 = \mathbf M+\Delta t\,\mathbf I, \qquad \mathbf J_n = \left. \frac{\partial \mathbf F_{\mathrm{red}}} {\partial \mathbf x^{n}} \right|_0 = -\mathbf M, 
\end{equation} 
and 
\begin{equation} 
\mathbf J_u = \left. \frac{\partial \mathbf F_{\mathrm{red}}} {\partial \mathbf u^{n+1}} \right|_0 = -\Delta t\,\mathbf B. 
\end{equation} 
Consequently, the eigenvalues $\mu_J$ of $\mathbf J_{n+1}$ and the eigenvalues $\mu_M$ of $\mathbf M$ satisfy \begin{equation} \mu_J = \mu_M+\Delta t , \label{eq:eigenvalue_shift} \end{equation} provided both matrices are evaluated at the same equilibrium operating point i.e. linearisation around a stationary point.
Therefore, the residual Jacobians obtained through AD contain the same stability information as the manually-derived linearisation while avoiding the need to derive the effective inductance matrix explicitly. In a common framework, the linearised discrete-time evolution operator may be written as 
\begin{equation} 
\delta\mathbf x^{n+1} = \mathbf A_d \delta\mathbf x^{n} + \mathbf B_d \delta\mathbf u^{n+1}, \end{equation} with 
\begin{equation} 
\mathbf A_d = - \mathbf J_{n+1}^{-1} \mathbf J_n, \qquad \mathbf B_d = - \mathbf J_{n+1}^{-1} \mathbf J_u. 
\end{equation} 

\section{Software implementation} 
\textsc{FreeGSNKE-JAX} is implemented using the JAX library \cite{jax2018}, which provides AD, JIT compilation, and hardware-accelerated execution on CPUs and GPUs. Since \textsc{FreeGSNKE-JAX} builds directly on the existing \textsc{FreeGS} and \textsc{FreeGSNKE} codes, the principal implementation effort lies in reformulating the equilibrium and circuit residuals introduced in Section~3 in a manner that is compatible with JAX transformations while retaining numerical efficiency. To achieve this, stateful components of \textsc{FreeGS} and \textsc{FreeGSNKE} are recast using a functional programming paradigm. Numerical routines are implemented as pure functions with immutable inputs and outputs, allowing them to be differentiated, vectorised and JIT compiled by JAX. Algorithms based on dynamic memory allocation, explicit Python loops or data-dependent control flow are reformulated using vectorised array operations and JAX-compatible control-flow primitives.

\subsection{Differentiable equilibrium residual} 
The most challenging part of the implementation is the equilibrium residual in Eq.~\eqref{eq:f_gs} because it requires identification of the plasma domain. Several modifications from the native \textsc{FreeGS} and \textsc{FreeGSNKE} implementations are needed to make it performant under JAX transformations. Critical-point identification is performed using fixed-size arrays and logical masks rather than dynamic lists of O- and X-points, while flood-fill operations are implemented using JAX-compatible control-flow primitives. The binary plasma-domain mask itself is not differentiated. Instead, sensitivity to plasma-boundary motion is captured through the dependence of the normalised flux $\psi_n$ on the magnetic-axis and boundary fluxes, $\psi_a$ and $\psi_b$. For current profiles satisfying $J_p=0$ at $\psi_n=1$, AD yields exact Jacobians of $\mathbf F_{\mathrm{GS}}$ away from topology-changing events such as creation or destruction of O-points or X-points, or transitions between limited and diverted configurations.

Boundary conditions may be imposed using either precomputed Green's functions or Green's functions evaluated on demand during residual evaluation. The former generally improves CPU performance at the cost of additional memory usage, while the latter reduces memory requirements and performs well on accelerators. In comparison to the fourth order sparse linear solvers used in \textsc{FreeGSNKE} to invert the elliptic GS operator, the DST-based solver in \textsc{FreeGSNKE-JAX} is second order accurate in space but is more efficient and scalable for larger problem sizes on both CPUs and GPUs. For the purposes of validation, we have also implemented a fourth order method that uses JAX's experimental sparse linear solver  \texttt{jax.experimental.sparse.linalg.spsolve}. This solver is not fully differentiable and is not performant on GPUs, and is only used to validate the results of the forward solver in section 5.

\subsection{Differentiable nonlinear solvers}

In the previous section, we have represented our static and time-evolving problems in the form
\begin{equation}
\mathbf F(\mathbf z; \boldsymbol \vartheta) = \mathbf 0
\label{eq:fz_nonlinresid}
\end{equation}
where $\mathbf z$ is the solution (root) to be found and $\boldsymbol \vartheta$ is the vector of parameters on which the solution depends. In \textsc{FreeGSNKE-JAX}, these problems can be solved using Newton-type methods, which use derivative information $d\mathbf F/d\mathbf z$ to navigate towards a root. From an implementation perspective, two variants of these methods are provided. In both cases, the iterative nonlinear solver itself is not wrapped in \texttt{jax.jit}. The solver contains conditional branches associated with convergence and robustness checks, and compiling the full iterative procedure can incur substantial overhead. Instead, the computationally expensive residual and Jacobian evaluations are \texttt{jit}-compiled, ensuring that the dominant numerical workload benefits from XLA optimisation.

\subsubsection{Newton solver}
In the simplest approach, which we call the `full-Newton', the Jacobian matrix can be assembled in full using JAX's forward-mode AD transformation \texttt{jax.jacfwd}. The Newton update is then obtained through a dense linear solve. This approach is straightforward to implement, but does not scale well when the size of the system being considered becomes larger. In \textsc{FreeGSNKE-JAX}, this approach works well for the reduced circuit residual $\mathbf F_{\mathrm {red}}$, Eq~\eqref{eq:reduced_residual}, but becomes less efficient for the static equilibrium residual $\mathbf F_{\mathrm{GS}}$ \eqref{eq:f_gs} and the full circuit residual $\mathbf F_{\mathrm{full}}$ \eqref{eq:full_residual}, which contain the flux vector $\boldsymbol \psi_p$ with $N_g$ degrees of freedom. The cost of assembling and factorizing the dense Jacobian scales poorly with problem size, making this approach impractical for high-resolution equilibrium calculations. For modest grid sizes up to $129 \times 129$, however, the approach remains feasible in terms of memory requirements and practical in terms of time to solution, especially when previous Jacobians are re-used.

\subsubsection{Newton-Krylov solver}
To avoid assembling the full dense Jacobian for large problems, we can use Newton-Krylov methods. These only require matrix-vector products that represent the action of the Jacobian matrix on a vector. In \textsc{FreeGSNKE-JAX}, we can use  exact JVPs provided by JAX's linearization function \texttt{jax.linearize} or we can use finite-difference approximations of JVPs as done in \textsc{FreeGSNKE} \cite{amorisco2024}. We find that finite-difference approximations reduce compilation and execution costs while providing comparable convergence behaviour for the static equilibrium problem sizes considered here. Exact JVPs remain available through JAX and are particularly useful for applications involving batched equilibrium solves through the \texttt{jax.vmap} transformation. Using finite-difference Jacobian–vector products in the forward solve remains compatible with computing sensitivities of the converged solution by implicit differentiation using AD derivatives of the residual.

\subsubsection{Efficient differentiation and Jacobian assembly}
Direct differentiation through the iterations of a nonlinear solver requires the storage of all intermediate iterates and can become both memory- and computationally-intensive. Instead, \textsc{FreeGSNKE-JAX} employs implicit differentiation based on the implicit function theorem. The converged solution can be viewed as an implicit mapping
$\mathbf z^* = \mathbf Z(\boldsymbol{\vartheta})$ 
satisfying the nonlinear residual \eqref{eq:fz_nonlinresid} such that 
\begin{equation}
\mathbf F \left( \mathbf Z(\boldsymbol{\vartheta}); \boldsymbol{\vartheta} \right) =0. 
\end{equation}
Differentiating with respect to the parameters gives 
\begin{equation} 
\frac{\partial \mathbf{z}^*} {\partial \boldsymbol{\vartheta}} = - \left[ \frac{\partial \mathbf F} {\partial \mathbf z} \right]^{-1} \frac{\partial \mathbf F} {\partial \boldsymbol{\vartheta}}. \label{eq-impdpsi} 
\end{equation} 

This approach avoids differentiating through the nonlinear iterations themselves and provides accurate sensitivities of the converged equilibrium with substantially reduced memory requirements. Depending on the problem size, the terms in Eq.~\eqref{eq-impdpsi} are obtained using Jacobian assembly and dense linear algebra or using JVPs and matrix-free iterative linear solvers (GMRES).

For efficient evaluation of derivatives, it is important to account for the relative dimensions of a function's inputs and outputs. Forward-mode AD is generally more efficient when the number of inputs is small, whereas reverse-mode AD is preferable when the number of outputs is small. Conceptually, forward-mode AD builds Jacobians column-by-column, whereas reverse-mode AD builds Jacobians row-by-row. In JAX, dense reverse-mode Jacobians may be computed using \texttt{jax.jacrev}, while vector--Jacobian products (VJPs) are obtained using \texttt{jax.vjp}.

For some applications, both the inputs and outputs of a function may have relatively small dimension, while the function itself depends implicitly on a large intermediate state. This occurs, for example, when constructing Jacobians of the reduced equilibrium-circuit model, \eqref{eq:reduced_residual} for Newton-iterations, sensitivity analysis, and linearisation (section 3.4). 
A naive reverse-mode AD strategy would require storing all the intermediate quantities associated with the full equilibrium flux vector \(\boldsymbol{\psi}_p\), containing \(N_g\) degrees of freedom.
To mitigate this, \textsc{FreeGSNKE-JAX} combines reverse-mode VJPs together with an adjoint-based method to assemble the Jacobian of the reduced model.
This avoids the explicit construction of derivative operators associated with the equilibrium flux field and has significantly lower memory requirements. Further details of the reduced Jacobian construction are given in \ref{app:jac_adjoint}.

\section{Numerical experiments}
\subsection{Validation with an analytic solution}
\begin{figure}
\centering
\includegraphics[width=0.8\textwidth]{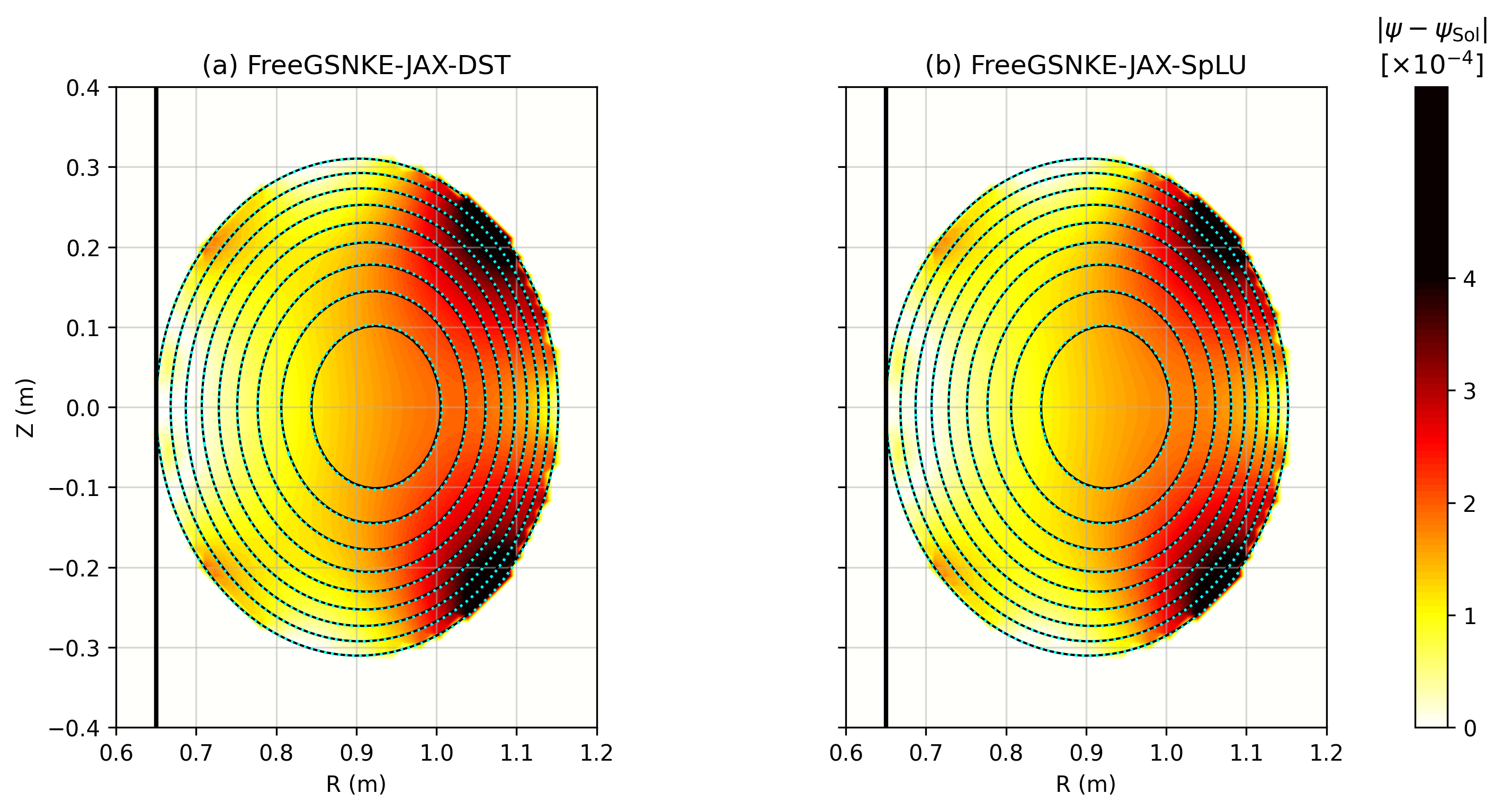}
\caption{Comparison of the numerical solution from \textsc{FreeGSNKE-JAX} with an analytic Solov'ev equilibrium for a fictional plasma in a limited configuration, using (a) DST-based linear solver (2nd order), and (b) Sparse-LU-based linear solver (4th order). The lines show isoflux contours for the analytical solution (thin solid black) and numerical solution (thin dotted blue). The shading represents the absolute difference in flux between the numerical and analytic solution $|\psi-\psi_{sol}|$. The thick black line shows one wall of the limiter.}
\label{fig1}
\end{figure}

We first verify \textsc{FreeGSNKE-JAX} by comparing results for the static GS solve with an analytic Solov'ev equilibrium, following the approach of Jeon \cite{jeon2015}. We create a simplified tokamak configuration comprising five independently powered PF coils and a rectangular limiter. The limiter is defined by a rectangle spanning $R\in[0.65,1.3]$ m and $Z\in[-0.5,0.5]$ m. The GS equation is solved on the computational domain $\Omega=[0.5,2.0]\times[-0.75,0.75]$ m using a uniform $129\times129$ grid. We use the Luxon-Brown model, with $\alpha_m=1.0$ and $\alpha_n=0.0$. This creates a profile that can be directly compared to a Solov'ev solution. We obtain a set of currents that creates an equilibrium with a target total plasma current $I_p=0.5$ MA and poloidal beta $\beta_p= 0.5$, while simultaneously satisfying an isoflux constraint defining a limited plasma configuration. Using these currents, we compare the solution from \textsc{FreeGSNKE-JAX} with the analytic Solov'ev solution:
\begin{equation}
    \psi_{sol} (r,z) = c_1 + c_2r^2 + c_3(r^4 - 4r^2z^2) + c_4 \left( r^2\log(r) - z^2 \right) + A_1\frac{r^4}{8} - A_2 \frac{z^2}{2}.
\end{equation}
The coefficients $A_1$ and $A_2$ are obtained by matching the imposed plasma current and poloidal beta to values obtained by integrating the profile functions over the identified plasma domain. The coefficients $c_1$-$c_4$ are obtained by matching the analytic solution to the boundary flux at 4 geometric points. The comparison between the analytic solution and the numerical solution is shown in figure \ref{fig1}. We find that the two agree very well for both the fourth order sparse linear solver (which we refer to as \textsc{FreeGSNKE-JAX}-SpLU) and the second order DST-based linear solver (which we refer to as \textsc{FreeGSNKE-JAX}-DST).

\subsection{Verification of gradients}
\begin{figure}
\centering 
\begin{subfigure}{0.48\textwidth} 
\centering \includegraphics[width=\linewidth]{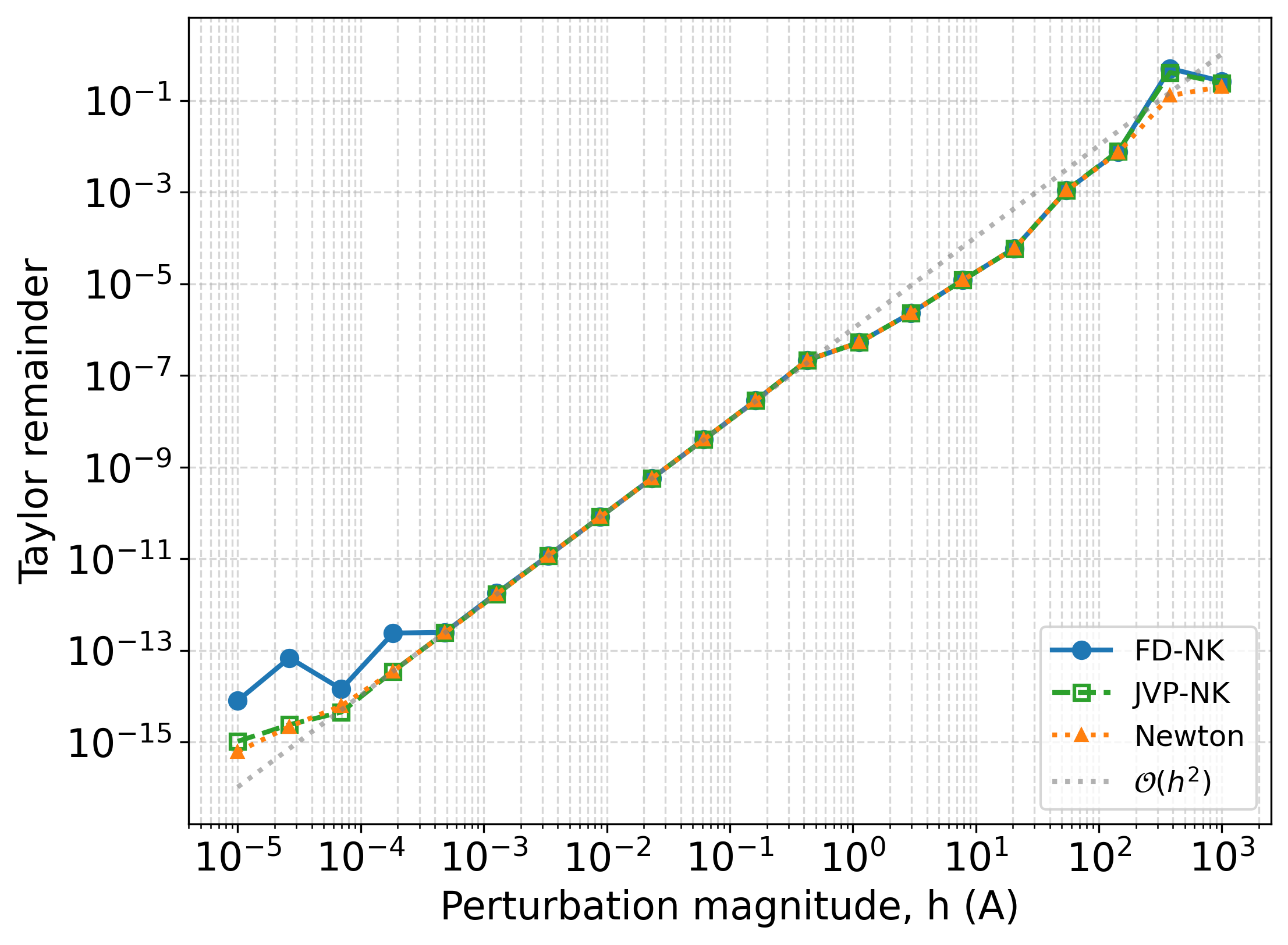} 
\caption{} \label{fig2a} 
\end{subfigure} 
\hfill 
\begin{subfigure}{0.48\textwidth} 
\centering \includegraphics[width=\linewidth]{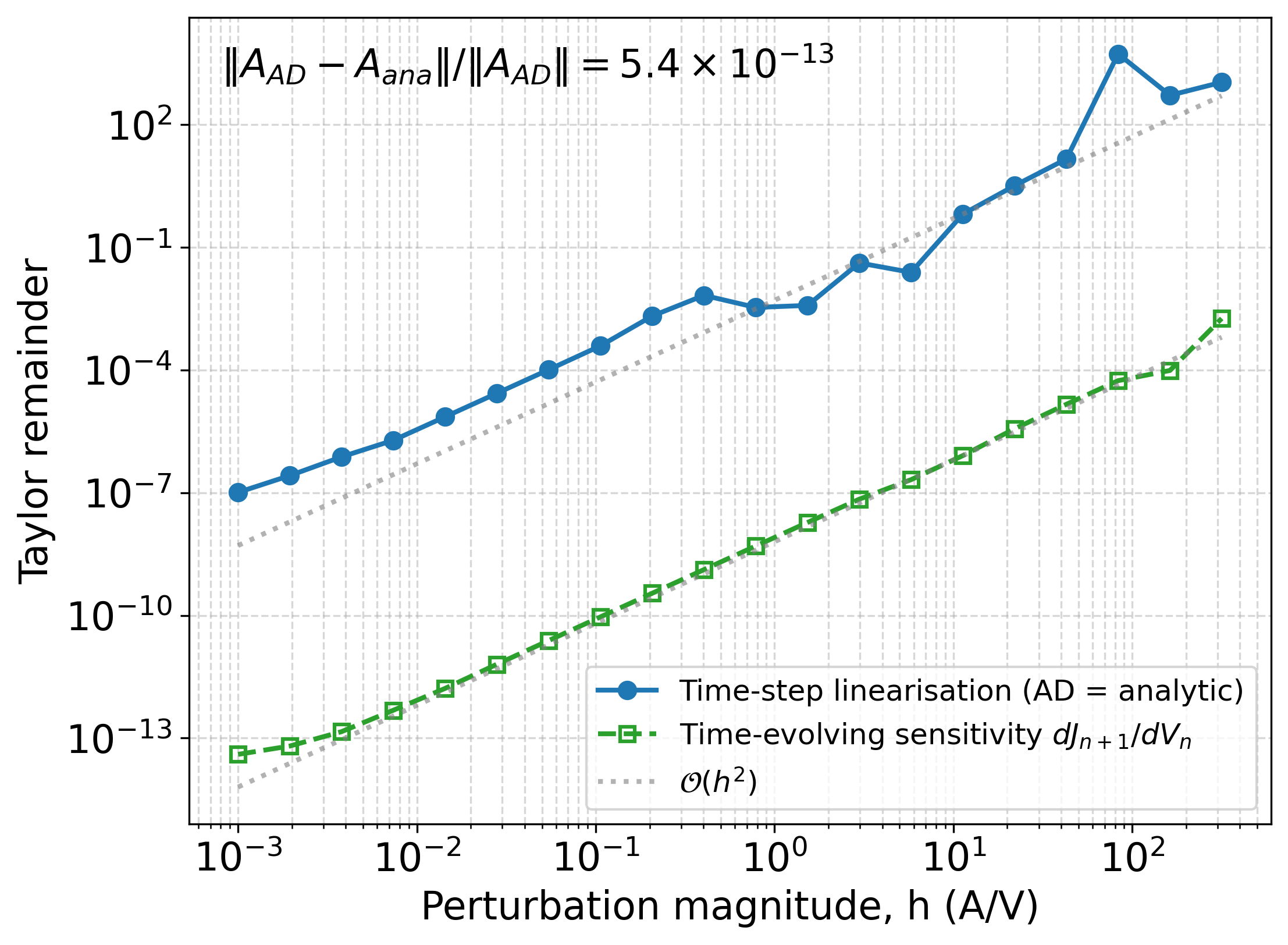} 
\caption{} \label{fig2b} 
\end{subfigure} 
\caption{Comparison of convergence of the second-order Taylor remainder as defined in Eq.~\eqref{eq:taylor2} for derivatives calculated in \textsc{FreeGSNKE-JAX}. (a) Derivatives of the static forward problem, with the cost function given by the radial position of the primary X-point. Results are shown for the finite-difference JFNK solver (solid), JAX-JVP matrix-free NK solver (dashed), and full-Jacobian Newton solver (dotted). (b) Derivatives of the time-dependent forward problem defined by the coupled circuit-equilibrium equations and their linearised time evolution. Results are shown for the analytically derived and AD-calculated linearisation (identical solid lines, filled circles) and nonlinear timestep (dashed line).} 
\label{fig2} 
\end{figure}
One of the capabilities of JAX that we wish to exploit in this solver is its automatic differentiation. Our implementation of the residual of the GS equation ($\mathbf F_{GS}$) is natively differentiable because it is implemented as a series of pure JAX functions. This is not necessarily the case for the Newton(-Krylov) schemes implemented for solving the forward static and time-evolving problems, however, because we use implicit differentiation to define custom gradient expressions. It is, therefore, important to verify that this implementation and the gradients we get from this are correct. 

To do this, we define suitable cost functions or quantities of interest, $\mathcal{J(\mathbf{x})}$, and calculate the gradient of this cost function with respect to input parameters $\mathbf x$. Suitable cost functions can include norms of the residual or flux, integral quantities like the poloidal beta or even localised targets like the position of the X-point of the plasma. The parameters include the prescribed profile parameters $\theta_p$, active metal currents $\mathbf I_{m,act}$ and total plasma current $I_p$. 

To verify the gradients from \textsc{FreeGSNKE-JAX}, we perturb our input parameters by small amounts, and compare the gradient produced by this finite difference approximation with the gradients calculated by JAX's built in gradient transformation (which exploits the implicit differentiation in our case). Using a Taylor series expansion, we can see that
\begin{eqnarray}
R_1 \equiv \left|\mathcal J(\mathbf{x} + h \delta \mathbf{x})-\mathcal J(\mathbf{x}) \right| = O(h), \\
R_2 \equiv \left|\mathcal J(\mathbf{x} + h \delta \mathbf{x})-\mathcal J(\mathbf{x}) - h \mathcal J'(\mathbf{x}) \cdot  \delta \mathbf{x} \right| = O(h^2), \label{eq:taylor2}
\end{eqnarray}
where $R_1$ and $R_2$ are, respectively, the first-order and second-order Taylor remainders and $\mathcal J'(\mathbf{x})$ is the gradient we wish to verify. By progressively reducing the perturbation size $h$ for a random perturbation vector $\delta \mathbf{x}$, the second-order Taylor residual should exhibit second-order convergence. 

For verification, we consider a reference MAST-U-like equilibrium, in a symmetric double-null configuration, with the current density defined by the Luxon-Brown model. First, we verify the gradients for the static forward problem with cost function as the radial position of the X-point and the input parameter vector as the set of active coil currents. In figure \ref{fig2}a, we compare the second-order Taylor remainders for the full Newton method, the finite-difference based NK solver and the exact JVP-based NK solver. We observe quadratic convergence for current perturbations of between $10^{-3}$A and $1$A.

Secondly, we verify the consistency of the linearised timestepping derived in section 3.4 as
\begin{equation} 
\delta \mathbf x^{n+1} = \mathbf A_d \delta \mathbf x^n, \qquad \mathbf A_d = -\mathbf J_{n+1}^{-1} \mathbf J_n. 
\end{equation} 
with cost function as the $\ell_2$-norm of the nonlinear residual $\mathbf{F}_{red}(\mathbf x^{n+1} + h\delta \mathbf x^{n+1}, \mathbf x^n + h\delta \mathbf x^n)$ and input parameter vector as the active currents and plasma current $\mathbf x=[\mathbf I_{act}, I_p]^T$ with the passive currents, voltages and profile parameters held fixed. In figure \ref{fig2}b, we plot the convergence of the cost-function for decreasing current perturbations for $\mathbf{A}_d$ derived analytically and $\mathbf{A}_d$ calculated from AD. For both cases, we observe identical quadratic convergence for current perturbations of between around $10^{-3}$A and $1$A. 

Finally, we verify gradients for the time-evolving forward problem with cost function as the radial position of the X-point after one timestep and the input parameter vector as the set of active coil voltages. In figure \ref{fig2}b, we observe quadratic convergence for voltage perturbations of between around $0.01$V and $100$V.

The observation of quadratic convergence only over a finite range of perturbation magnitudes is expected. For large perturbations, higher-order nonlinear terms become significant and the asymptotic $O(h^2)$ behaviour is lost. For very small perturbations, numerical errors arising from floating-point precision, nonlinear solver tolerances and Krylov solver tolerances dominate the residual. The verification of the discrete-time evolution operator $\mathbf A_d$ is particularly sensitive because it relies on the cancellation of two independently computed Jacobian contributions. Consequently, even small errors in $\mathbf J_n$, $\mathbf J_{n+1}$ or the GS reduction can become visible in the Taylor residual. 

The existence of a clear quadratic convergence regime therefore provides strong evidence that the implicit differentiation, reduced circuit-residual Jacobians and associated linearised timestep operator are implemented correctly, and that the resulting sensitivities and gradients for both the static and time-evolving problems are consistent with the underlying nonlinear equations.

\subsection{Validation with equilibrium reconstructions of MAST-U shot}
Next, we verify our static forward GS solver in JAX against MAST-U equilibria reconstructed using the EFIT++ code. The machine description and equilibrium data are obtained from Pentland et al \cite{pentland2024,pentland2025} for MAST-U shot 45425, featuring a conventional divertor. For all times, we define an initial guess for the plasma component using an elliptical profile and use Picard steps until the tolerance falls below a certain threshold, subsequently using NK steps until a target threshold is met. In these simulations, we use a target relative tolerance $\epsilon_{rel}< 10^{-6}$, with NK-steps starting when $\epsilon_{rel}<0.11$. This allows some iterations for the initial guess to relax to within the basin of attraction of the NK-solver.

\begin{figure}
\centering
\includegraphics[width=0.98\textwidth]{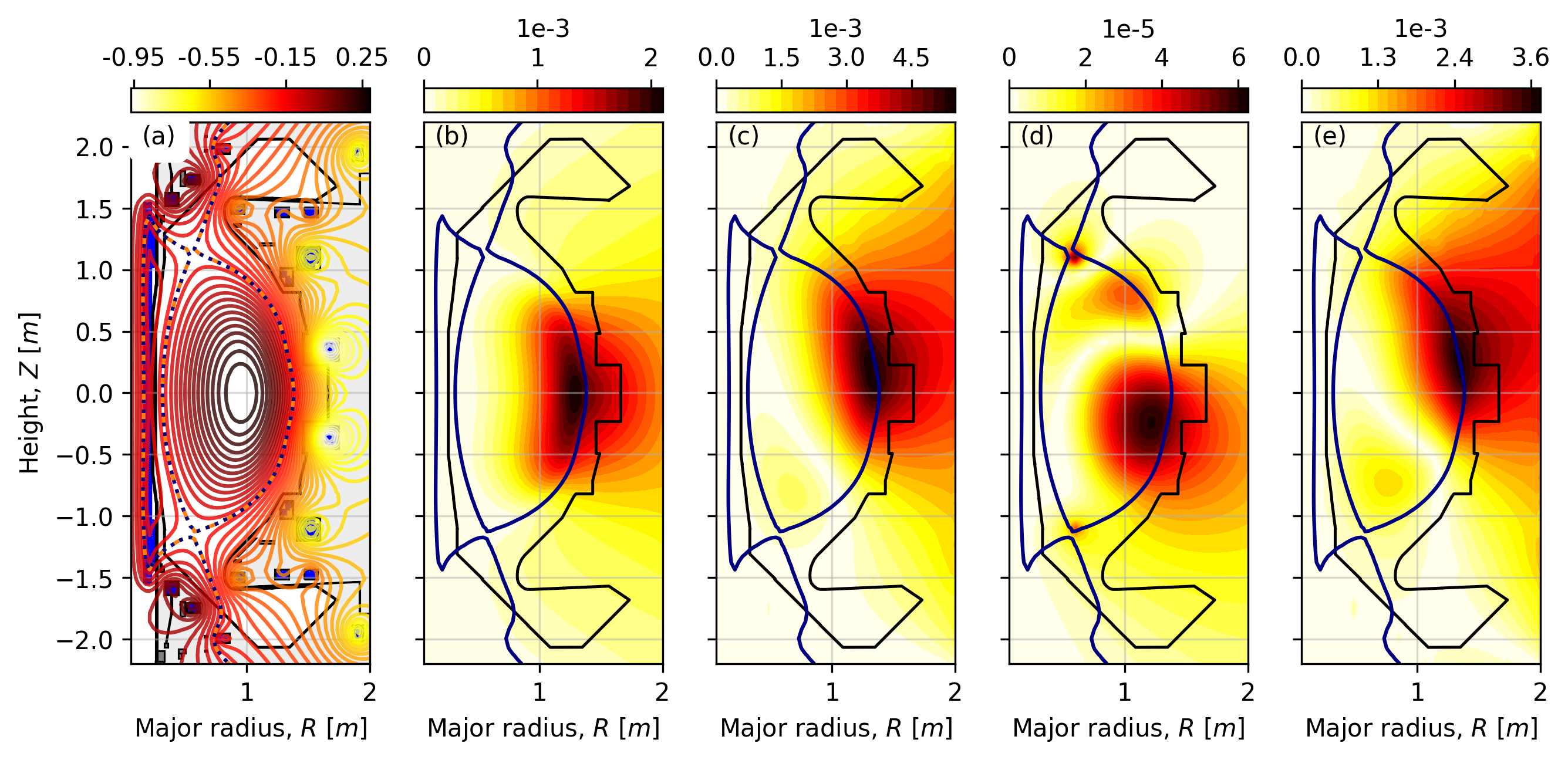}
\caption{Comparison of the numerical solution from \textsc{FreeGSNKE-JAX} with \textsc{FreeGSNKE} and EFIT++ reconstructions for MAST-U shot 45425 ($t=0.70$s). (a) Isoflux contours of $\psi$, with the evaluated separatrix in blue dotted line and the separatrix from \textsc{FreeGSNKE} in orange dashed line. (b) The absolute difference in $\psi$ between \textsc{FreeGSNKE-JAX}-DST and \textsc{FreeGSNKE}. (c) The absolute difference in $\psi$ between \textsc{FreeGSNKE-JAX}-DST and EFIT++ reconstruction. (d) The absolute difference in $\psi$ between \textsc{FreeGSNKE-JAX}-SpLU and \textsc{FreeGSNKE}. (e) The absolute difference in $\psi$ between \textsc{FreeGSNKE-JAX}-SpLU and EFIT++ reconstruction. The EFIT++ reconstruction, machine configuration, coil and passive-structure currents, and profile parameters for MAST-U shot 45425 are taken from Pentland et al. \citep{pentland2024} licensed under CC BY-NC-SA 4.0. Changes: the EFIT++ data were used as inputs to new forward equilibrium solves, and panels (c) and (e) show differences between those solutions and the EFIT++ poloidal flux. This figure is licensed under CC BY-NC-SA 4.0.}
\label{fig3}
\end{figure}

Figure \ref{fig3} shows a comparison of the numerical solution obtained using \textsc{FreeGSNKE-JAX} with the solution obtained using the native \textsc{FreeGSNKE} solver and with the EFIT++ reconstruction at $t=0.70s$, which corresponds to the flat-top phase. We compare results for both the DST-based and sparse linear solvers. The error between the \textsc{FreeGSNKE-JAX}-SpLU and the native \textsc{FreeGSNKE} solver (which also uses a 4th order sparse linear solver) is of the order of $10^{-5}$, giving us confidence that \textsc{FreeGSNKE-JAX} is implemented correctly. Using \textsc{FreeGSNKE-JAX}-DST produces slightly larger differences of the order of $10^{-3}$ on the grid-size considered here ($65 \times 65$), concentrated towards the outboard mid-plane. This is observed in the comparison with both the native \textsc{FreeGSNKE} solver (figure \ref{fig3} (b)) and with the EFIT++ reconstructions (figure \ref{fig3} (c)). 

\begin{figure}
\centering
\includegraphics[width=0.98\textwidth]{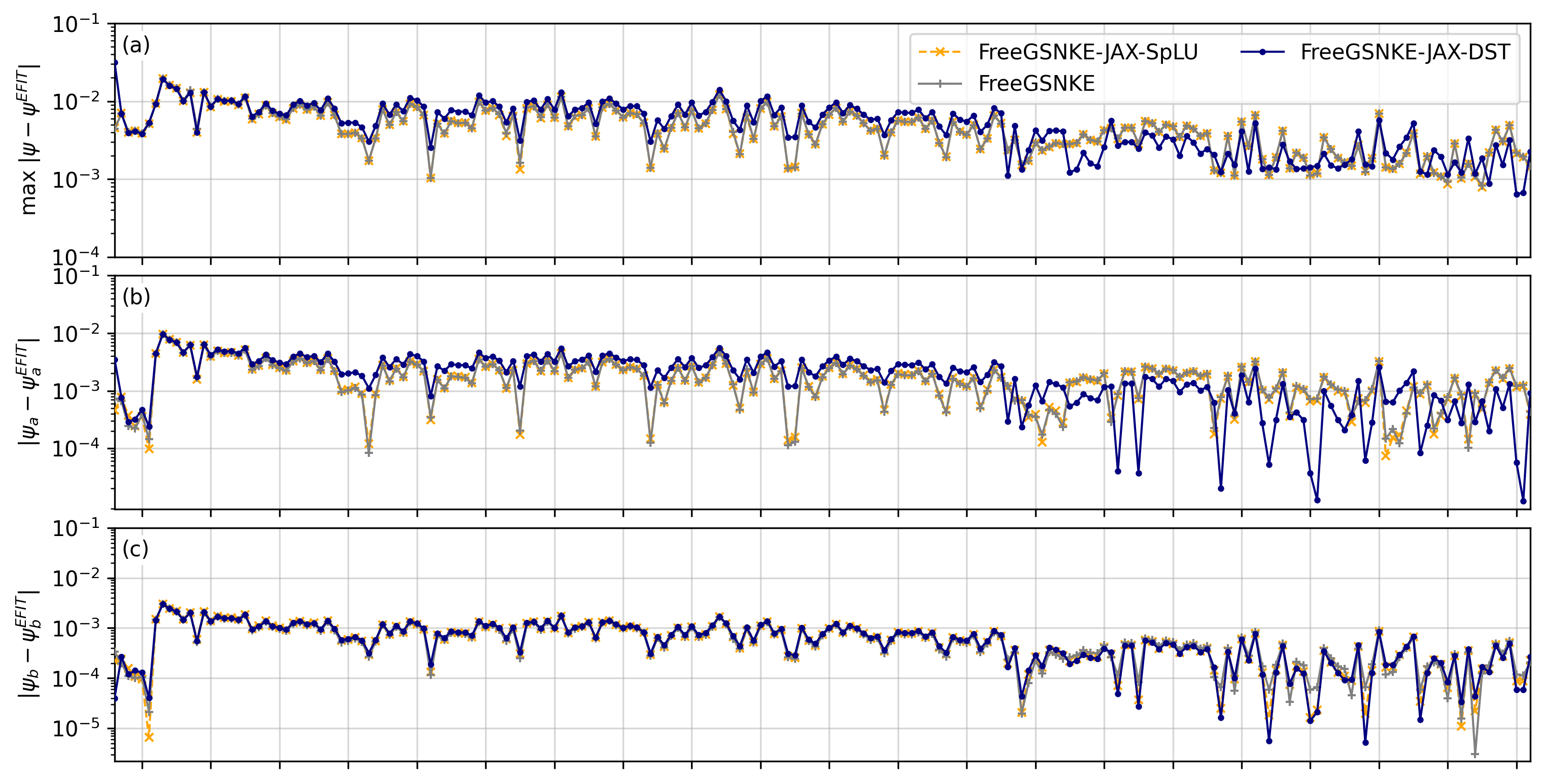}
\includegraphics[width=0.98\textwidth]{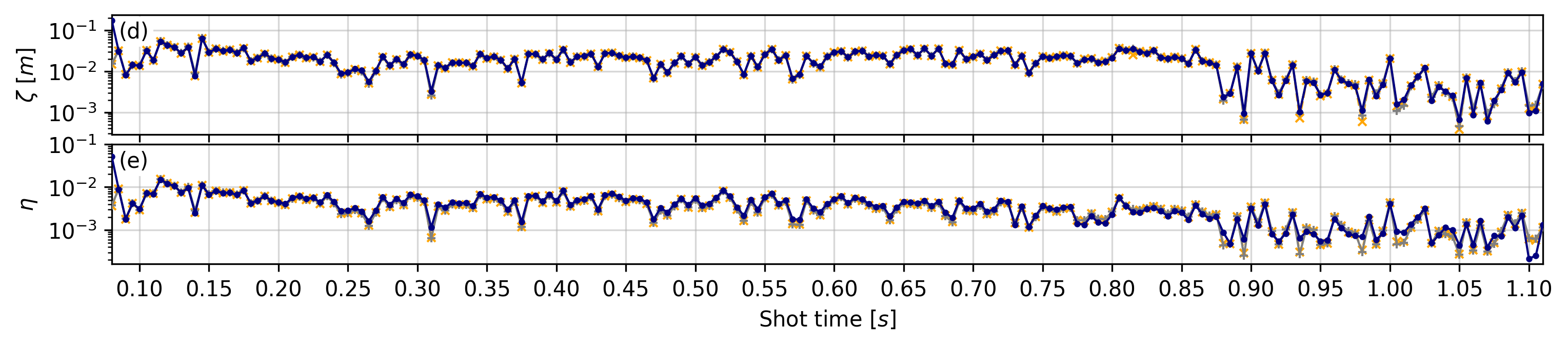}
\includegraphics[width=0.98\textwidth]{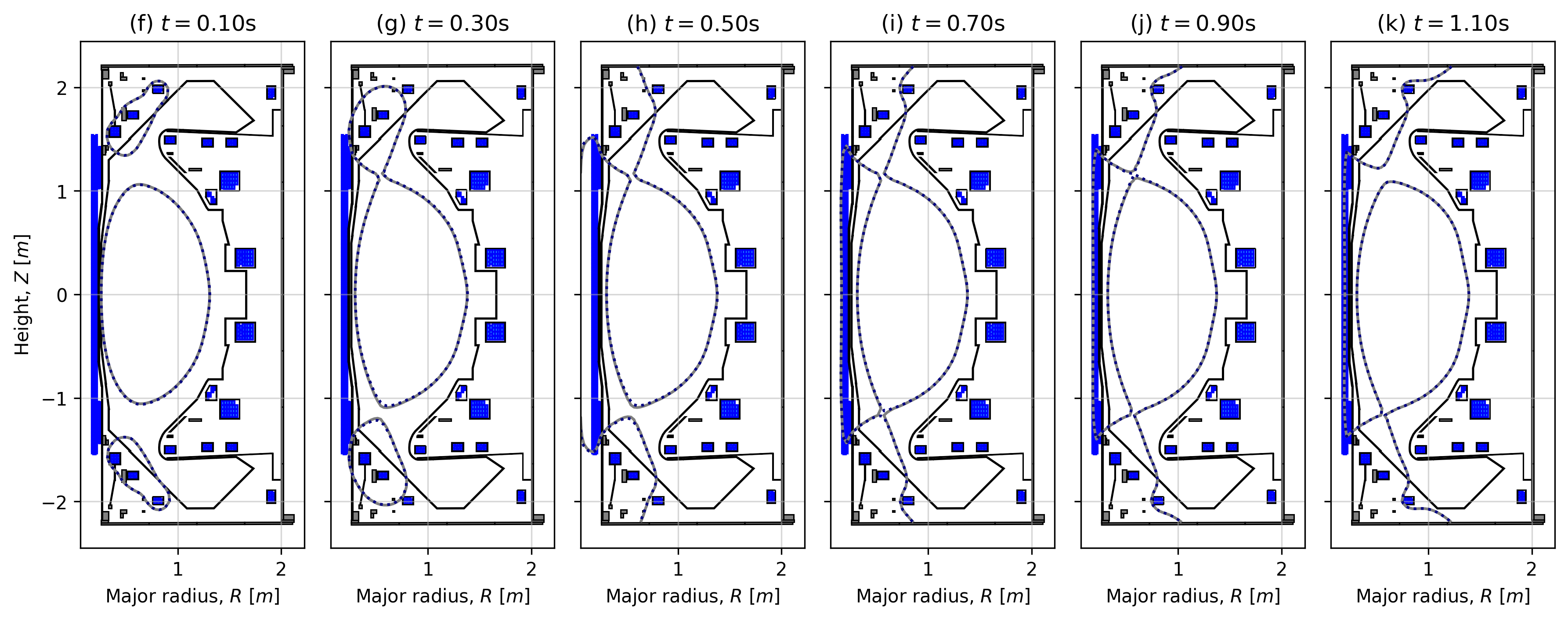}

\caption{Comparison of the numerical solution from \textsc{FreeGSNKE-JAX} with \textsc{FreeGSNKE} and EFIT++ reconstructions for a complete MAST-U shot. From top (a) Maximum absolute difference in $\psi$ (b) Absolute difference in $\psi$ at the magnetic axis, (c) Absolute difference in $\psi$ at the plasma boundary, (d) The metric $\zeta$, which quantifies the maximum Euclidean distance between points on the separatrix (e) The metric $\eta$ quantifying the non-overlapping areas between the plasma domains. (f-k) Separatrices from \textsc{FreeGSNKE-JAX}-DST (dotted blue) and EFIT++ (solid grey). For (a)-(e) the comparison is with respect to $\psi$ from EFIT++. As for \ref{fig3}, EFIT++ data obtained from Pentland et al. \citep{pentland2024}, licensed under CC BY-NC-SA 4.0. Changes: the EFIT++ data were used as inputs to new forward equilibrium solves; panels (a)–(e) show errors relative to the EFIT++ flux and separatrix, and panels (f)–(k) overlay the EFIT++ separatrix on the computed ones. This figure is licensed under CC BY-NC-SA 4.0.}
\label{fig4}
\end{figure}     
Next, we consider a comparison of solutions for the entire shot. We calculate the maximum absolute difference between the flux, and the difference between the fluxes at the magnetic axis and plasma boundary. These results are shown in figure \ref{fig4}{a-c} and show that \textsc{FreeGSNKE-JAX} produces results comparable to the native \textsc{FreeGSNKE} solver. The effect of using a 2nd order linear solver is stronger on the flux at the magnetic axis than the flux at the plasma boundary. As a result of this, the plasma boundaries calculated are not significantly affected by the choice of linear solver. This is observed in figure \ref{fig4}(d-e), where we plot the maximum Euclidean distance between equivalent points on the plasma boundary (last closed flux surface or separatrix) obtained using \textsc{FreeGSNKE-JAX} and the separatrix obtained from the EFIT++ reconstructions (figure \ref{fig4}d), and another scalar measure of the overlap between the separatrices (figure \ref{fig4}e). Finally, in figure \ref{fig4}(f-k), we plot the separatrices calculated by \textsc{FreeGSNKE-JAX} and the separatrices calculated from the EFIT++ reconstructions at different time instances during the shot and observe that there is no visible difference.

The results of this exercise support the conclusion that the static solver in \textsc{FreeGSNKE-JAX} is implemented correctly and can accurately resolve free-boundary plasma equilibria, with the same level of accuracy as the native \textsc{FreeGSNKE} solver. We also conclude that the second-order DST-based linear solver does not show any noticeable fall in accuracy compared to the fourth-order sparse linear solvers. Consequently, we will not discuss the sparse linear solver any further and assume that the DST-based linear solver is the default choice.
\subsection{Validation with re-simulation of MAST-U shot}
\begin{figure}
\centering
\includegraphics[height=0.9\textheight]{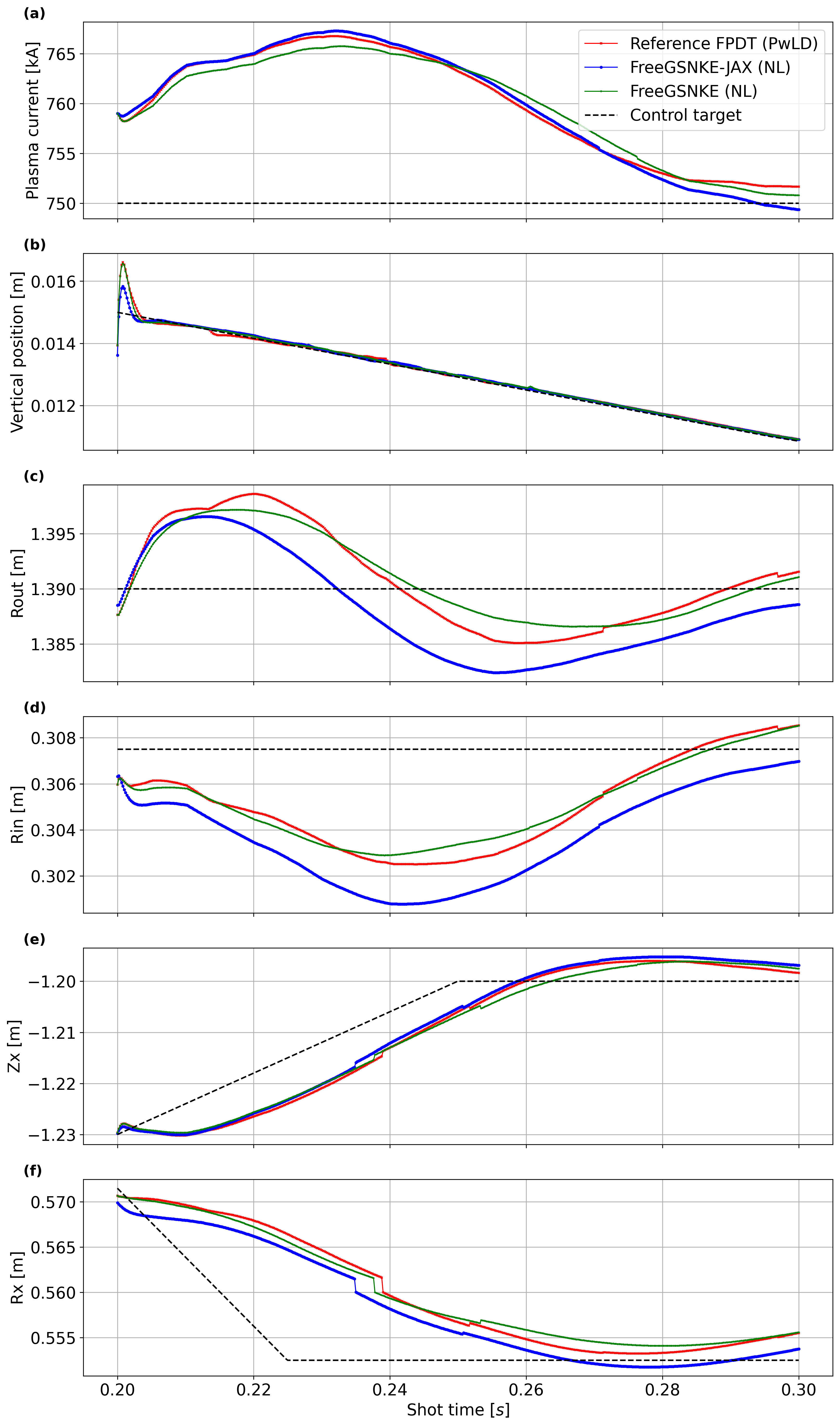}
\caption{Evolution of key plasma quantities during re-simulation of MAST-U shot 52570. Panels show, from top (a) Total plasma current (b) Averaged vertical position of the toroidal current density (c) Outboard and (d) inboard mid-plane radius (e) Vertical and (f) radial positions of lower X-point. Lines show reference FPDT data using a piecewise linear evolution (PwLD) from Pentland et al. \cite{pentland2026} (red), fully nonlinear evolution in \textsc{FreeGSNKE} using voltages calculated on-the-fly by FPDT (green), and fully nonlinear evolution in \textsc{FreeGSNKE-JAX} using prescribed voltages from the FPDT.}
\label{fig5}
\end{figure}

\begin{figure}
\centering
\includegraphics[width=0.98\textwidth]{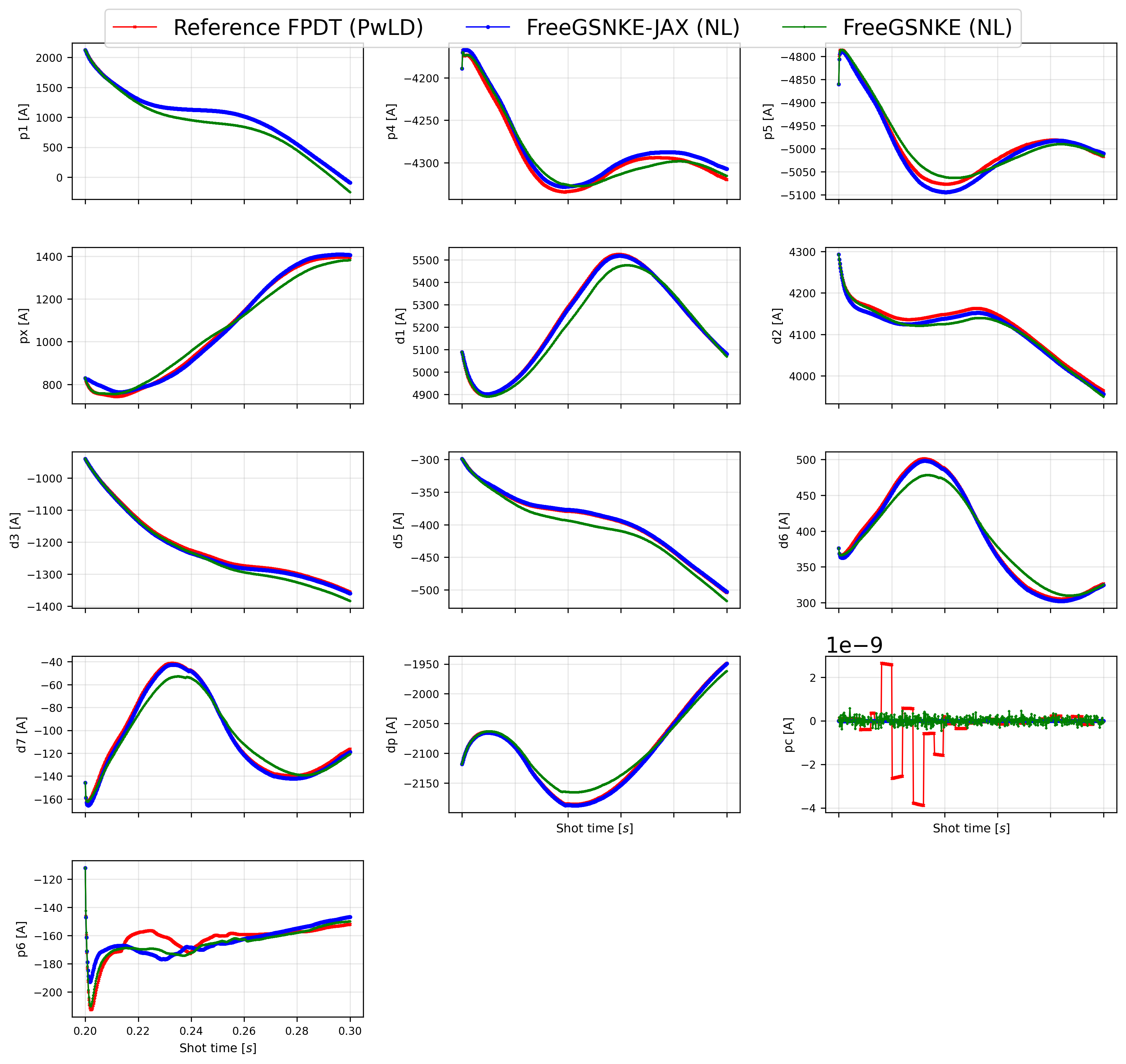}
\caption{Evolution of active coil currents during re-simulation of MAST-U shot 52570. Lines as in previous figure. }
\label{fig6}
\end{figure} 
Next, we validate the ability of \textsc{FreeGSNKE-JAX} to solve the time-evolving forward problem by re-simulating MAST-U shot 52570, featuring a Super-X divertor. The calibrated machine models, initial conditions, time-evolving profile parameters and resistivities are obtained from Pentland at al. \cite{pentland2026} and we use the same computational domain, grid-size ($65\times65$), time-step ($\Delta t = 0.2$ms) and retained number of passive vessel modes ($30$). The active coil voltages are obtained using the \textsc{FreeGSNKE} Pulse Design Tool (FPDT), which uses a virtual representation of the plasma control system on MAST-U. We use these voltages in \textsc{FreeGSNKE-JAX} and simulate the evolution of the plasma state over $0.1$s in the flat-top phase during which the position of the primary X-point is moved. Because of the sensitivity of the vertical instability, an explicit feedback-based vertical controller for the P6 coil, identical to the one in FPDT, was included in the \textsc{FreeGSNKE-JAX} simulation.

Figure \ref{fig5} shows the evolution of the plasma current and plasma targets using the reduced state in \textsc{FreeGSNKE-JAX}, compared with a fully nonlinear and piecewise-linear simulation from \textsc{FreeGSNKE}.  In figure \ref{fig6}, we plot the evolution of the active coil currents. In both figures, we observe good agreement between all the simulations. The small differences between the nonlinear \textsc{FreeGSNKE} and \textsc{FreeGSNKE-JAX} simulations are due to differences in the higher-order passive vessel modes retained in the dynamics, while the discrepancies between the piece-wise linear and nonlinear simulations are fully consistent with previous studies \cite{pentland2026}. 

It is also worth comparing the computational cost of the different approaches. On a Macbook Pro M5, the fully nonlinear \textsc{FreeGSNKE} simulation takes approximately 7 minutes, whereas the reduced-state \textsc{FreeGSNKE-JAX} simulation takes approximately 2 minutes. In comparison, the full-state \textsc{FreeGSNKE-JAX} simulation takes approximately 1 minute on an Nvidia H200 GPU. These results demonstrate that \textsc{FreeGSNKE-JAX} can accurately resolve the fully nonlinear evolution of free-boundary plasma equilibria, while offering substantial computational speed-ups, particularly with the use of modern GPU hardware.

\section{Applications}
Following the numerical experiments in the previous section, we now demonstrate some applications where the features of \textsc{FreeGSNKE-JAX} can be used.

\subsection{Batched evaluation of plasma equilibria}
\textsc{FreeGSNKE-JAX} allows batched evaluation of plasma equilibria using the $\texttt{jax.vmap}$ transformation. By coupling our fully differentiable and JIT-compiled residual $\mathbf F_{GS}$ with a JIT-compiled matrix-free Newton root-finder from the \textit{Optimistix} library \cite{optimistix2024}, we can create custom batch-friendly static equilibrium solvers that can solve large sets of problems at the same time on the GPU.

\begin{figure}
\centering
\includegraphics[width=1.0\textwidth]{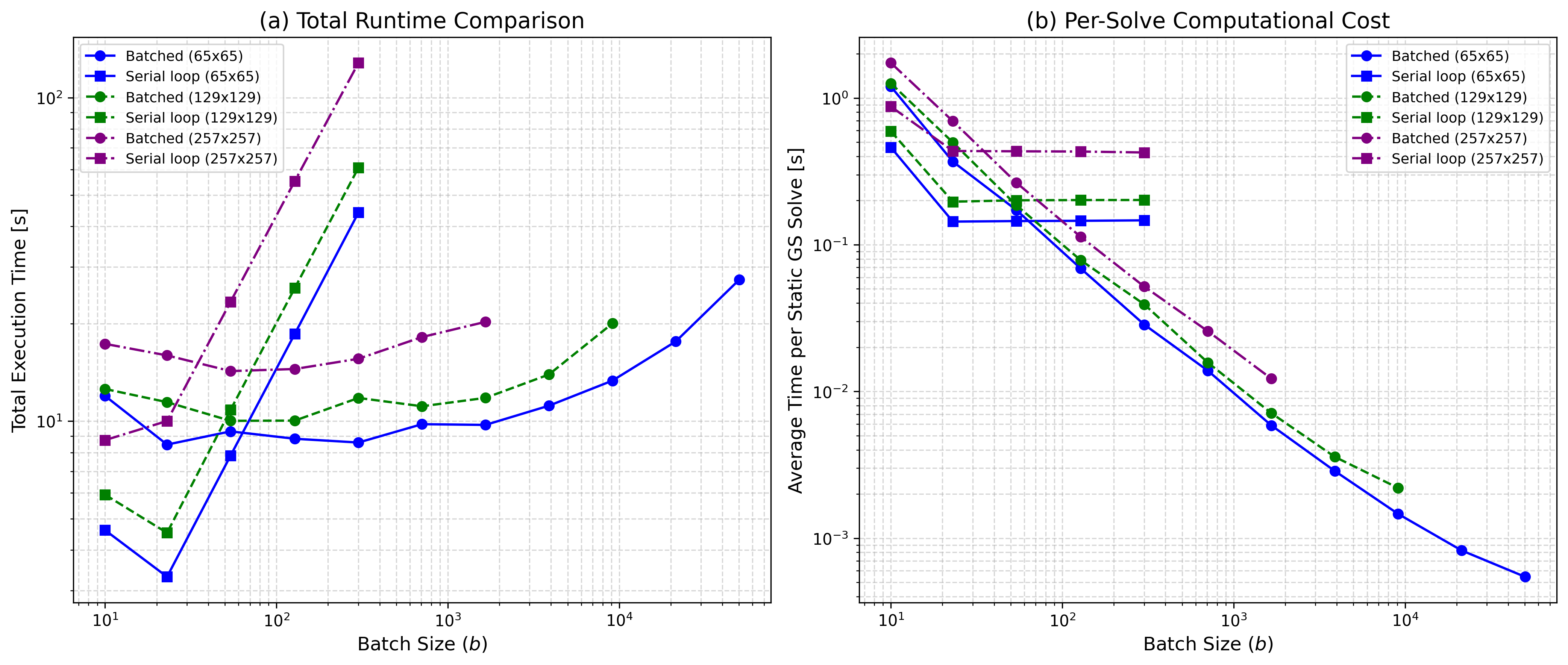}
\caption{Comparison of the (a) total computational time (left), and (b) average computational time per static GS solve, for batched and serial static solvers on an Nvidia H200 GPU, for varying batch sizes and grid sizes.}
\label{fig7}
\end{figure}

For example, figure \ref{fig7} shows representative timings for solving plasma equilibria while varying the total plasma current $I_p$ on an Nvidia H200 GPU with 141 GB of memory. For each grid resolution, both the serial and batched solvers are initialized from the same equilibrium - corresponding to a reference plasma current $I_{p,0}$. The serial solver uses the default NK scheme in \textsc{FreeGSNKE-JAX}, whereas the batched solver uses the \textit{Optimistix} matrix-free Newton method.

For small batch sizes (less than 100), the batched solver is slower than serial evaluation due to JAX compilation overhead, which is included in the reported timings. However, as batch size increases, the GPU becomes more efficiently utilised and the average computational cost per equilibrium decreases substantially. For a grid resolution of $65\times65$, the average cost per equilibrium reaches approximately $0.5$~ms at batch sizes approaching $5\times10^4$. For larger grids, memory requirements increase, reducing the maximum achievable batch size and increasing the average cost per equilibrium. These results demonstrate the ability of \textsc{FreeGSNKE-JAX} to efficiently evaluate large ensembles of free-boundary equilibria on modern accelerator hardware.

\subsection{Sensitivity analysis}
\begin{figure}
\centering
\includegraphics[width=1.0\textwidth]{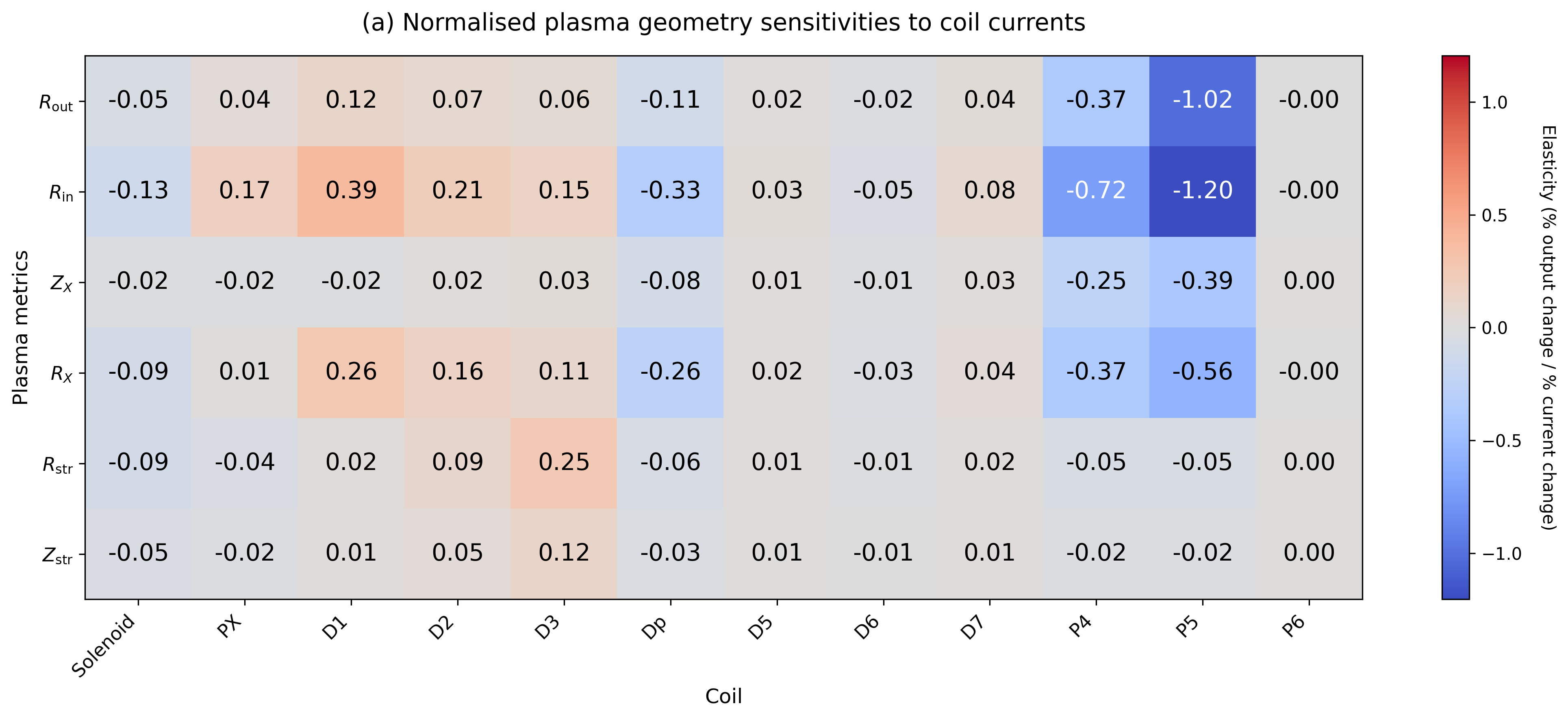}\\
\includegraphics[width=1.0\textwidth]{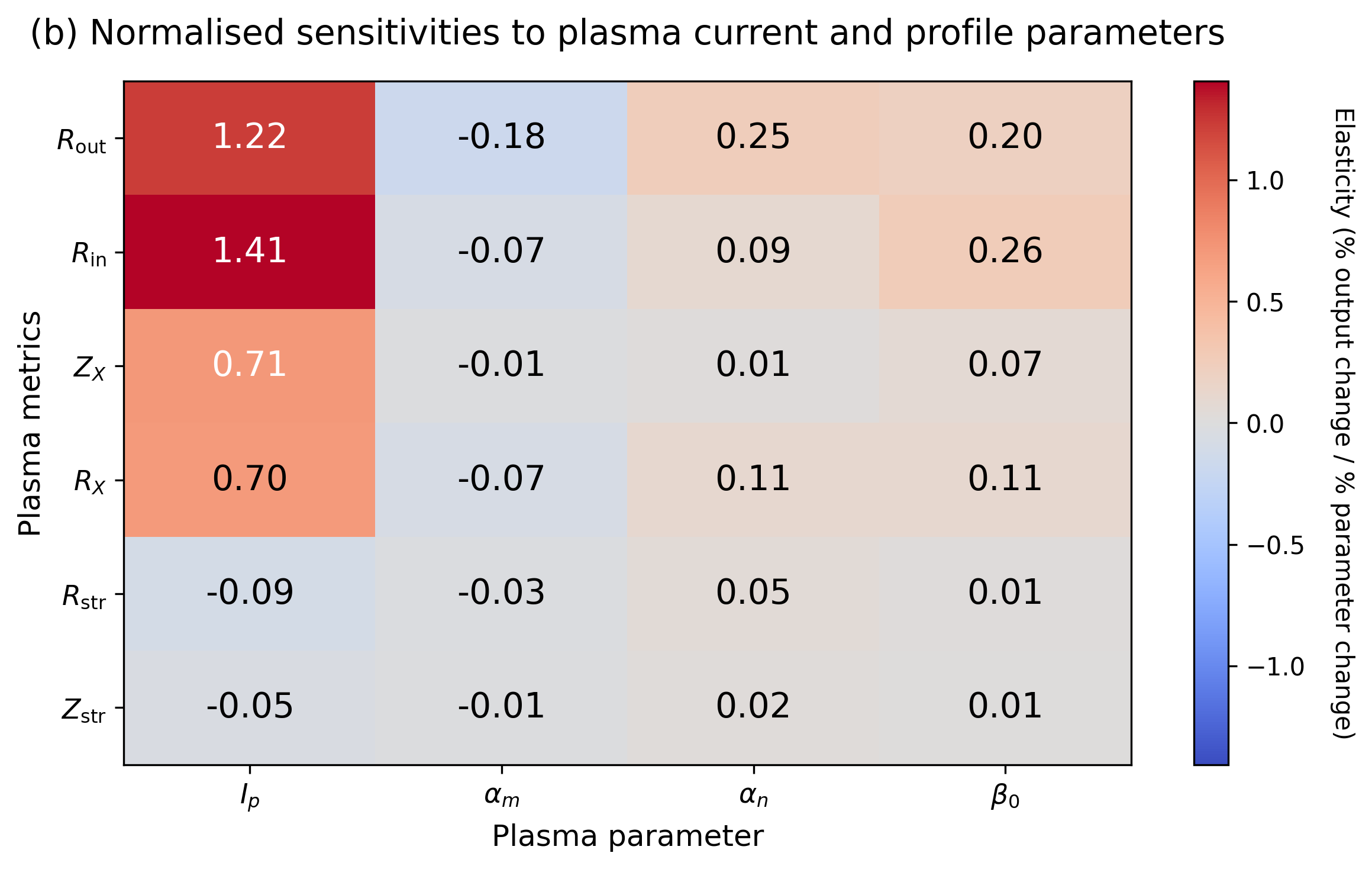}

\caption{Sensitivity analysis of plasma quantities of interest to active coil currents and plasma profile parameters. The colours and numbers inside each cell indicate the sign and magnitude of the normalized sensitivity (percent change in output produced by a one-percent change in the input). A blue colour (negative value) means that an increase in the current or profile parameter (on the horizontal axis) leads to a decrease in the quantity of interest (on the vertical axis).}
\label{fig8}
\end{figure}

\textsc{FreeGSNKE-JAX} allows us to calculate gradients of quantities of interest of the plasma equilibrium using JAX's AD transformations ($\texttt{jax.grad}$, $\texttt{jax.jacfwd}$, $\texttt{jax.jacrev}$). These use the chain rule to couple JAX's native AD with the implicit differentiation of the converged solution of the static and time-evolving problems. For example, figure \ref{fig8} compares the sensitivities of several different quantities of interest, namely the inboard and outboard mid-plane radii, the vertical and radial position of the lower X-point, and the vertical and radial position of the strike-point, to the coil currents and plasma profile parameters for a representative diverted MAST-U like equilibrium. The sensitivities are normalized by the magnitudes of the inputs and outputs so that they can be more fairly compared with each other. The magnitudes in the figure show the percentage change in output plasma metric for a one percent change in the input coil current or plasma parameter. The current profile uses the Luxon-Brown model and the total plasma current and poloidal Beta are constraints. In this example, it is clear that the current in the P5 coil has the most influence on the metrics of interest - a $1\%$ increase in the current in P5 decreases the in-board and out-board mid-plane radii by roughly $1\%$ too.

\subsection{Gradient-based optimisation}
\label{sec:inverse}
The gradients can also be used to find currents and voltages that lead to a prescribed
plasma state. These types of problems are more commonly known as inverse GS problems
and are widely used in plasma scenario design. The static inverse problem consists of
finding active coil currents that lead to a plasma equilibrium with desired properties,
for example, with a particular boundary or with particular locations of X-points. The
time-evolving inverse problem consists of finding coil voltages that lead to a desired
plasma state. In this section, we demonstrate how these problems are solved in
\textsc{FreeGSNKE-JAX}. As a representative scenario, we consider the design of a
MAST-U-like symmetric double-null equilibrium with a total plasma current of $400$\,kA
and a plasma current density profile parametrised using the formulation of Lao et al.\
\cite{lao1985}. The initial state is a limited equilibrium at $350$\,kA.

We pose both the static and the time-evolving problem as a nonlinear least-squares
problem,
\begin{equation}
\min_{\mathbf u}\ \mathcal{J}(\mathbf u) = \tfrac{1}{2}\|\mathbf r(\mathbf u)\|^2,
\label{eq:lsq_cost}
\end{equation}
where $\mathbf u$ are the control variables (currents or voltages) that we wish to find.
The residual vector $\mathbf r$ stacks residuals that depend on the plasma, namely the
plasma-shape residuals $\mathbf r_{\mathrm{s}}$ and, where required, a plasma-current
residual, with problem-specific regularisation terms. We denote the weights of the
plasma-dependent residuals by $w$ and those of the regularisation terms by $\lambda$.
The shape residuals measure the discrepancy between the computed and target plasma
shapes. We define the shape by the inboard and outboard midplane separatrix locations
and the upper and lower X-points, and consider two formulations.

The first formulation uses the normalized-flux to constrain the four points above
to lie on the plasma boundary, and the derivative of the normalized-flux to set enforce the locations of the X-points:
\begin{equation}
\mathbf r^{\psi}(\psi) = \begin{bmatrix}
\psi_N(R_k,Z_k) - 1, & k=1,\dots,4\\[2pt]
\sqrt{w_{\mathrm{null}}}\,\partial_R\psi_N(R_j,Z_j), & j=3,4\\[2pt]
\sqrt{w_{\mathrm{null}}}\,\partial_Z\psi_N(R_j,Z_j), & j=3,4
\end{bmatrix}.
\label{eq:res_psin}
\end{equation}
The null condition is imposed through the two components of the gradient rather than
through $|\nabla\psi_N|$ or $|\nabla\psi_N|^2$, whose Jacobians are respectively
undefined and zero at a null point. 

The second formulation compares explicit evaluation of plasma-shape descriptors: the outboard and
inboard midplane separatrix radii and the coordinates of the lower X-point,
$\mathbf g = (R_{\mathrm{out}}, R_{\mathrm{in}}, Z_{\mathrm X}, R_{\mathrm X})$, with
their targets $\mathbf g^{\ast}$\,:
\begin{equation}
\mathbf r^{g}(\psi) = \sqrt{w_g}\,\big(\mathbf g(\psi) - \mathbf g^{\ast}\big).
\label{eq:res_shape}
\end{equation}
We write $\mathbf r_{\mathrm s}$ for either $\mathbf r^{\psi}$ or $\mathbf r^{g}$.

We compare two optimisers from \texttt{scipy.optimize}. The first is L-BFGS-B, supplied
with $\mathcal{J}$ and its gradient
$\nabla\mathcal{J} = (\partial\mathbf r/\partial\mathbf u)^{\mathsf T}\mathbf r$,
obtained by reverse-mode differentiation. The second is a trust-region nonlinear
least-squares (NLLSQ) method, based on a local Gauss--Newton approximation, which uses
the Jacobian $\partial\mathbf r/\partial\mathbf u$ itself. Only a few rows of
$\mathbf r$ depend on the plasma, while the regularisation rows have constant Jacobians.
The plasma-dependent rows are obtained from a single \texttt{jax.vjp}, whose pullback is
vectorised with \texttt{jax.vmap} over the corresponding unit cotangents, at a cost
comparable to a few gradient evaluations. Because the residuals, controls and optimiser
can each be changed independently, different formulations are straightforward to
explore, which is a practical strength of \textsc{FreeGSNKE-JAX}.

\subsubsection{Static inverse problem}
\label{sec:inverse_static}
First, we consider the static inverse problem of determining the active coil currents
that produce the target equilibrium. The residual vector is
\begin{equation}
\mathbf r(\mathbf I) = \begin{bmatrix} \mathbf r_{\mathrm{s}}\big(\psi(\mathbf I)\big)\\
\sqrt{\lambda}\,\mathbf I \end{bmatrix},
\label{eq:static_res}
\end{equation}
where $\psi(\mathbf I)$ is the equilibrium at $I_p = 400$\,kA for the controlled coil
currents $\mathbf I\in\mathbb{R}^{11}$, with the P6 coil current held fixed. The small
Tikhonov regularisation $\lambda$ selects a solution among the many current vectors that
meet the targets.

\begin{figure}
\centering
\begin{subfigure}{0.98\textwidth}
  \centering
  \includegraphics[width=\textwidth]{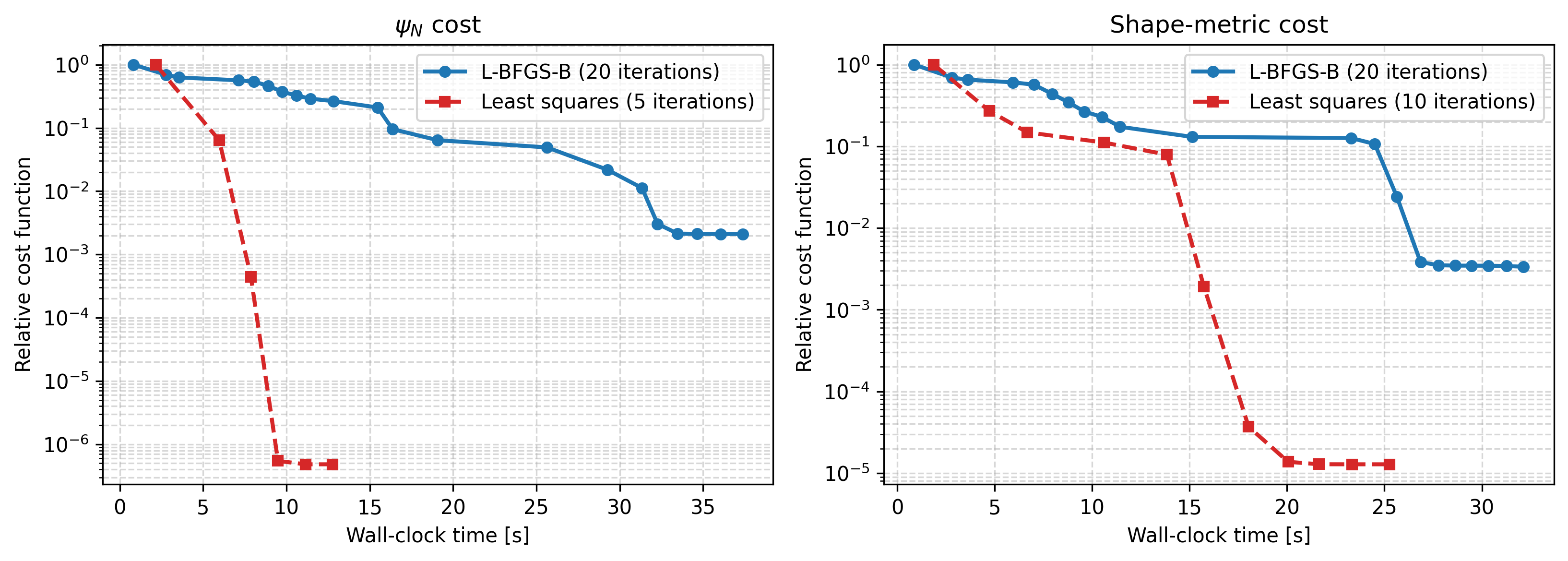}
  \caption{}
  \label{fig9a}
\end{subfigure}

\vspace{0.5em}
\begin{subfigure}{0.75\textwidth}
  \centering
  \includegraphics[width=\textwidth]{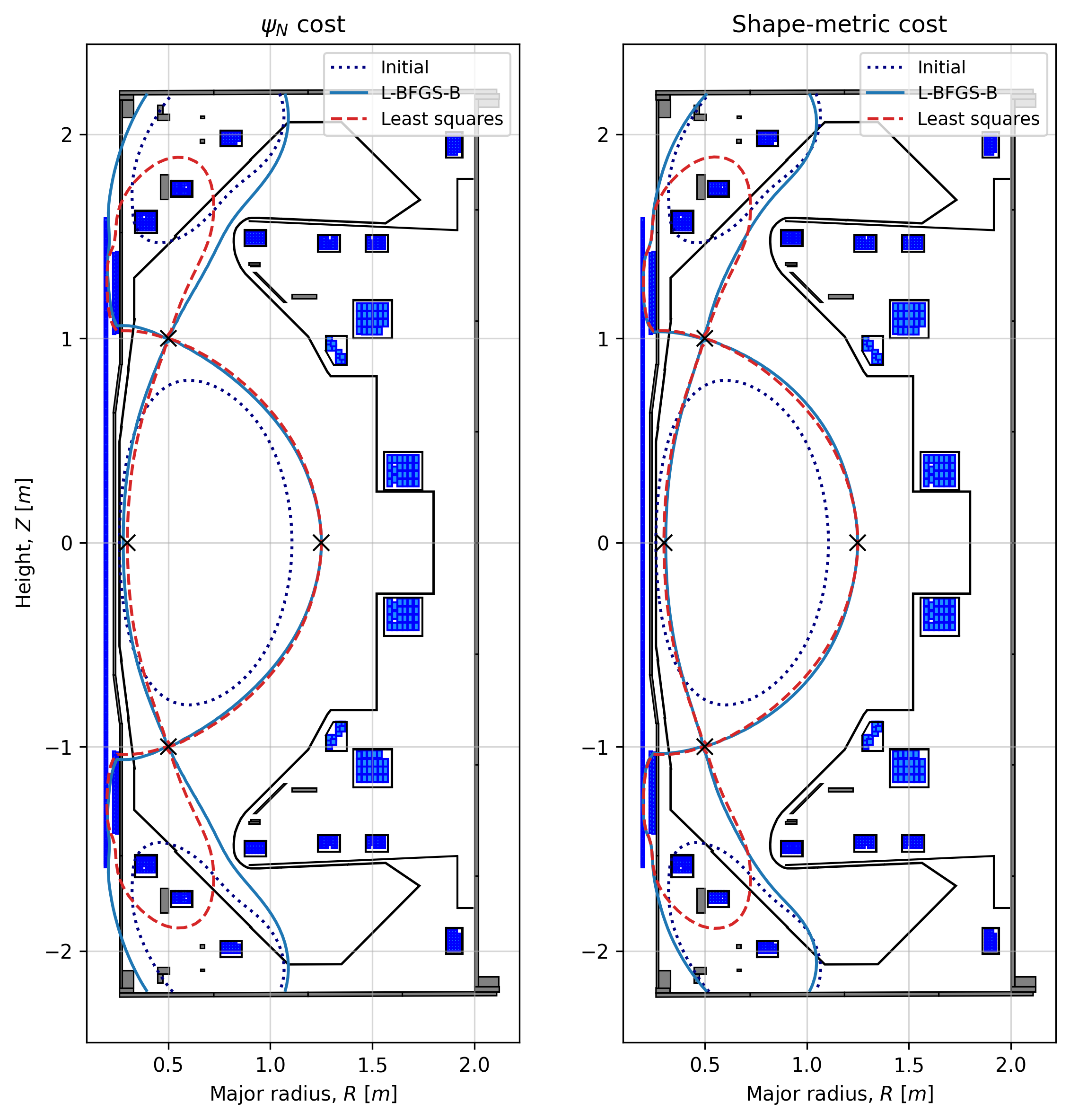}
  \caption{}
  \label{fig9b}
\end{subfigure}
\caption{Static inverse optimisation with L-BFGS-B (blue, solid) and NLLSQ (red,
dashed), using the normalised-flux residuals (left) and the geometric residuals (right).
(a) Relative cost against wall-clock time; each marker is an accepted iterate and the
legend gives the number of iterations. (b) Initial (dotted) and optimised plasma
boundaries; crosses mark the target points.}
\label{fig9}
\end{figure}

Figure~\ref{fig9} compares the two residual formulations and the two optimisers. All runs were performed on a Macbook Pro M5. NLLSQ
meets all targets to within $1$\,mm for both formulations, in five iterations (about
$13$\,s) for the normalised-flux residuals and ten iterations (about $25$\,s) for the
geometric residuals. In both cases the remaining cost is set by the regularisation term,
and both formulations give essentially the same equilibrium, which is also insensitive
to the choice of weights. Within the same number of iterations, L-BFGS-B reduces the
cost by two to three orders of magnitude and places both X-points to within $1$\,mm,
but leaves the inboard midplane radius several millimetres to centimetres from its
target, and its result depends strongly on the weights.

The different convergence behaviour can be explained by the structure of the residual
Jacobian. Although the inboard radius is itself strongly sensitive to the coil currents,
every coil that moves it also moves the X-point radius in the same direction (cf.\
Figure~\ref{fig8}). Moving the inboard boundary relative to the X-point is therefore the
weakest direction of this problem. L-BFGS-B converges slowly along this direction,
whereas the Gauss--Newton method captures it directly through the Jacobian and reaches
the target in a few iterations.

\subsubsection{Time-evolving inverse problem}
\label{sec:inverse_dynamic}
Next, we consider the time-evolving inverse problem of determining the active-coil
voltage waveforms that drive the transition from the limited $350$\,kA plasma to the
$400$\,kA double-null plasma over $20$\,ms. The controls are the voltages
$\mathbf V_1,\dots,\mathbf V_N$ at the $N$ implicit time steps, and the plasma state at
each time $t_n$ is obtained by evolving the coupled plasma--circuit system. The residual
vector is
\begin{equation}
\mathbf r(\mathbf V) = \begin{bmatrix}
\mathbf r_{\mathrm{s}}\big(\psi(t_N;\mathbf V)\big)\\[2pt]
\sqrt{w_I}\,\big(I_p(t_N;\mathbf V)/I_p^{\ast} - 1\big)\\[2pt]
\sqrt{\lambda_{\Delta}}\,\big(\mathbf V_{n+1}-\mathbf V_{n}\big)_{n=1}^{N-1}\\[2pt]
\sqrt{\lambda_{0}}\,\big(\mathbf V_{n}-\mathbf V^{(0)}_{n}\big)_{n=1}^{N}
\end{bmatrix},
\label{eq:dynamic_res}
\end{equation}
where the shape residuals are evaluated at the final time, $I_p^{\ast} = 400$\,kA is the
target plasma current, and $\mathbf V^{(0)}$ is the initial voltage waveform. There are
far more voltages than plasma-dependent residuals, so many waveforms can meet the
targets. The last two blocks select among them: the smoothing term penalises changes
between consecutive steps, and the deviation term keeps the solution close to the
initial waveform. Both were needed in practice; without the deviation term, the
optimiser found solutions with unrealistically large coil voltages.

Each evaluation of $\mathbf r$ runs the full time-evolving simulation, and its gradient
or Jacobian is obtained by differentiating through all time steps, exactly as in the
static case. We consider a $20$\,ms transition with $N = 5$ time steps of $4$\,ms, and
obtain $\mathbf V^{(0)}$ by linearly interpolating the coil currents between their
initial values and a static inverse solution and applying the circuit equation
$V_j = R_jI_j + L_j\dot{I}_j$. All runs are performed on a single Nvidia H200 GPU.

\begin{figure}
\centering
\includegraphics[width=0.98\textwidth]{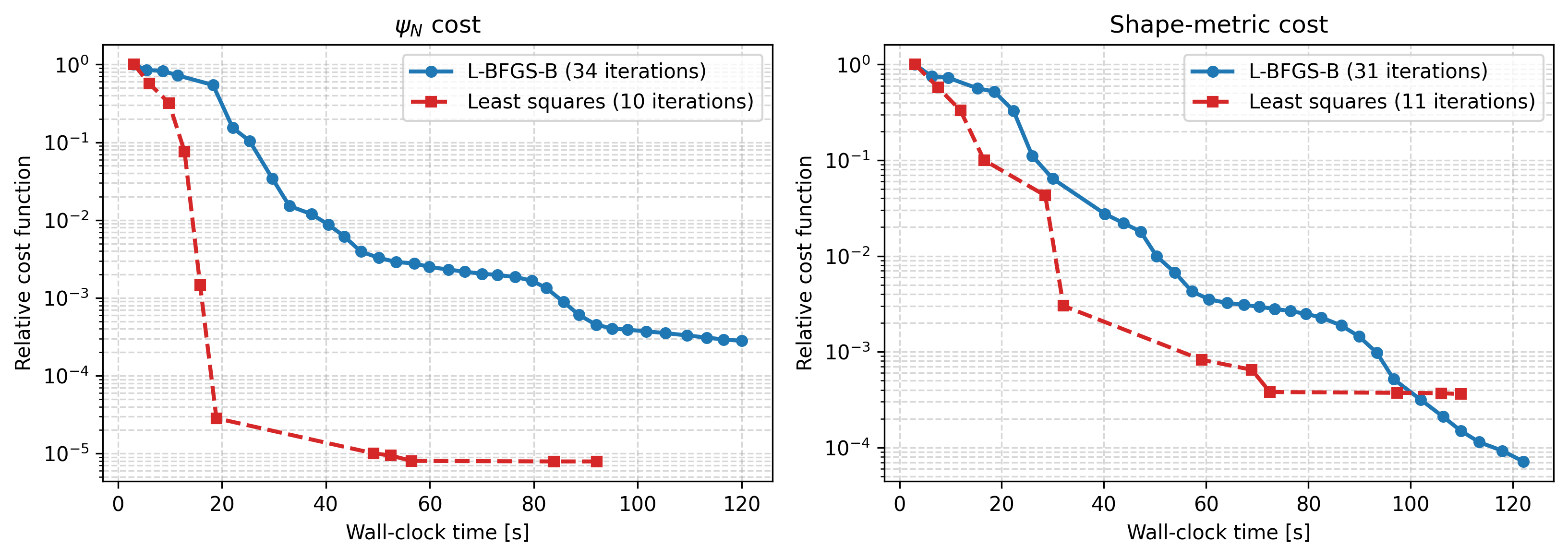}
\caption{Time-evolving inverse optimisation with L-BFGS-B (blue, solid) and NLLSQ (red,
dashed), using the normalised-flux residuals (left) and the geometric residuals (right):
relative cost against wall-clock time. Each marker is an accepted iterate and the legend
gives the number of iterations.}
\label{fig10}
\end{figure}

\begin{figure}
\centering
\includegraphics[width=0.98\textwidth]{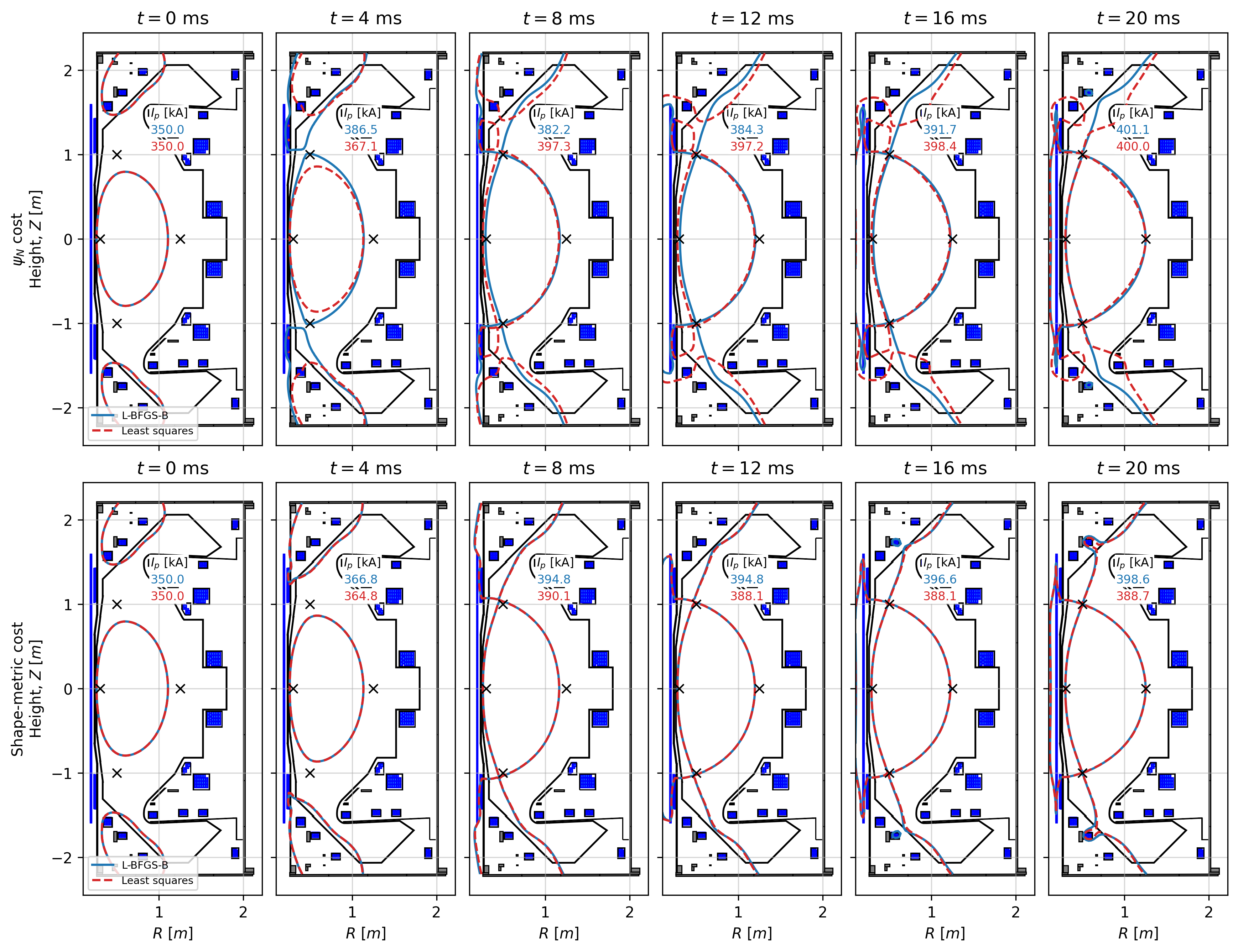}
\caption{Plasma boundary at each time step of the optimised trajectories with L-BFGS-B
(blue, solid) and NLLSQ (red, dashed), for the normalised-flux residuals (top) and the
geometric residuals (bottom), with the plasma current of each. Crosses mark the target
points.}
\label{fig11}
\end{figure}

\begin{figure}
\centering
\includegraphics[width=0.98\textwidth]{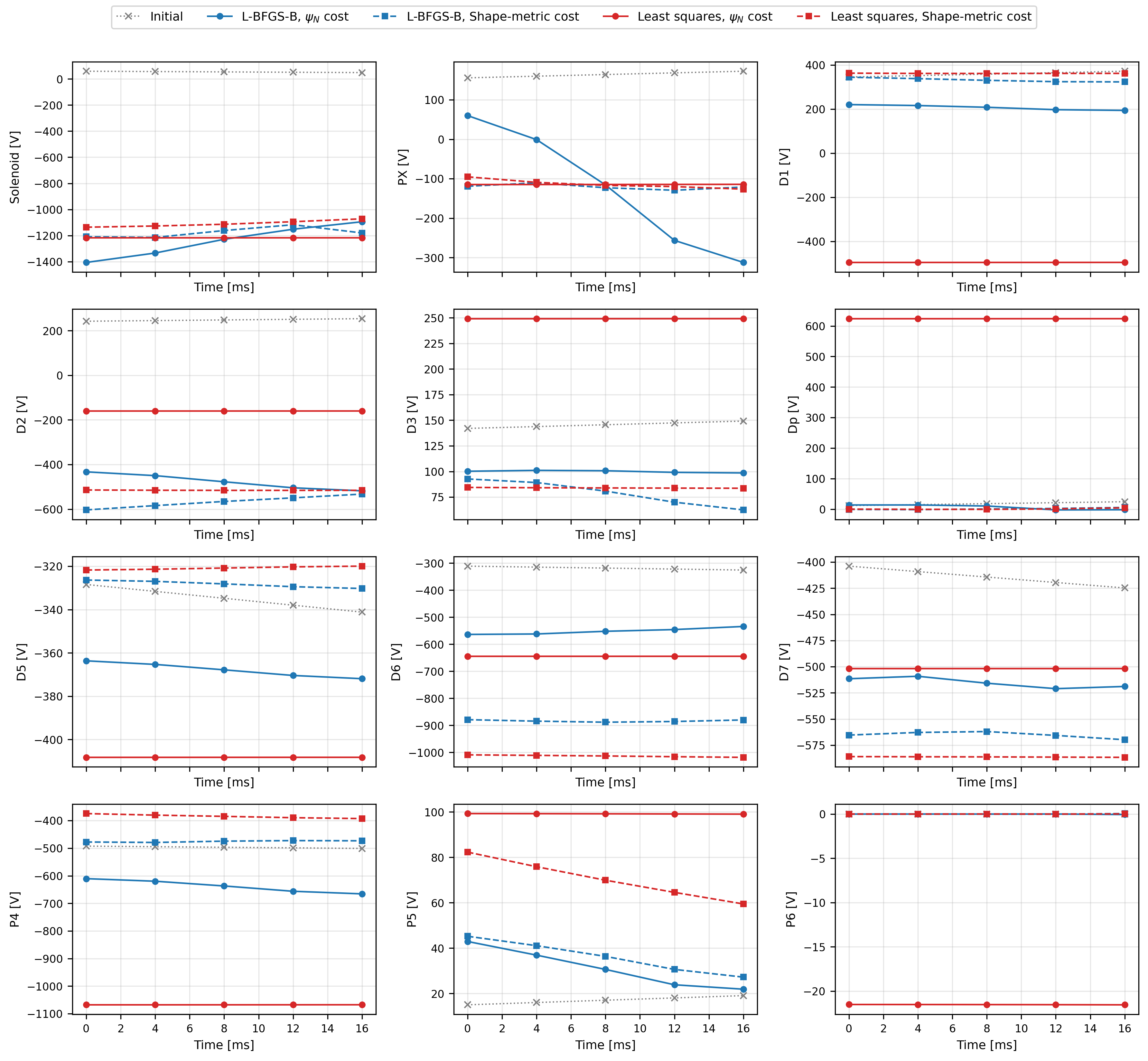}
\caption{Initial (grey, dotted) and optimised active-coil voltages with L-BFGS-B (blue)
and NLLSQ (red), for the normalised-flux residuals (solid, circles) and the geometric
residuals (dashed, squares).}
\label{fig12}
\end{figure}

Figures~\ref{fig10}--\ref{fig12} show the results. With the normalised-flux residuals,
NLLSQ meets all targets: the final plasma current is $400$\,kA, the boundary is within
about $1$\,mm of the target, and both X-points are formed at the target locations,
within about one minute. L-BFGS-B required a larger null-point weight
$w_{\mathrm{null}}$ to form the X-points, and then reached the targets less accurately,
along a different trajectory. With the geometric residuals, the ranking is reversed.
NLLSQ reduces the cost faster at first but then stalls with the final current at
$389$\,kA, whereas L-BFGS-B continues to descend and reaches $399$\,kA with the shape
within $1$\,mm. Neither optimiser was better for both formulations. We also tested
replacing the final-time current target with a linear current ramp, with one current
residual per time step; this made the optimisation harder, and it followed the ramp only
approximately and required larger coil voltages.

These results show that the optimised trajectories are not unique: they depend on the
initial waveform, the residual formulation, the optimiser and the relative weighting of
the terms. With exact gradients and Jacobians available for any quantity derived from
the time-evolving simulation, such choices can be easily explored.

\textsc{FreeGSNKE-JAX} thus provides a practical basis for designing plasma scenarios
with gradient-based optimisation, and future studies will apply it to machine-specific
problems with more realistic tokamak and plasma profiles and with alternative voltage vector parameterizations, such as piecewise-linear or spline-based voltage waveforms, for longer-duration control scenarios.

\section{Concluding remarks} 
In this paper, we have presented \textsc{\textsc{FreeGSNKE-JAX}}, a differentiable and hardware-accelerated framework for free-boundary tokamak equilibrium calculations that uses the JAX library. Building on the open-source \textsc{\textsc{FreeGSNKE}} codebase, we express the plasma equilibrium and circuit equations as a set of nonlinear residuals that are implemented using JAX-compatible numerical operators, enabling efficient execution on CPUs and GPUs, automatic differentiation, and integration with gradient-based optimisation and sensitivity analysis. We have implemented differentiable Newton-type solvers for finding the roots of these residual equations, with custom derivatives of the converged solutions defined using the implicit function theorem. To reduce memory requirements, we employ an efficient adjoint formulation based on vector-Jacobian products that avoids the explicit construction of large dense Jacobian matrices.

We validated the static solver against analytic Solov'ev equilibrium and equilibrium reconstructions of MAST-U equilibria, showing excellent agreement with EFIT++ and native \textsc{FreeGSNKE} solutions across a range of equilibrium configurations.
We validated the time-evolving solver by re-simulating part of a MAST-U shot in the flat-top phase during which the primary X-point is moved. 
We also verified the gradients obtained through AD and implicit differentiation using Taylor-series convergence tests, confirming the correctness of the implemented derivative calculations.

Following validation, we demonstrated several applications enabled by \textsc{\textsc{FreeGSNKE-JAX}}. We demonstrated its ability to solve large ensembles of static equilibria on modern GPU hardware and, by formulating suitable differentiable cost functions, applied it to gradient-based optimisation and inverse-design studies of static and time-evolving plasma equilibria. These optimisation workflows produce coil-current and voltage trajectories suitable for feed-forward scenario design and plasma control studies.

The current implementation nevertheless has several limitations that provide opportunities for further development. 
Firstly, differentiability of the equilibrium residual with respect to the poloidal flux requires the toroidal-current density to decrease smoothly to zero at the plasma boundary. This ensures that the Jacobians used by both the Newton-type solvers and the implicit differentiation framework are well defined. For equilibria with strong edge currents, such as proposed STEP operating scenarios, the edge-current layer must therefore be adequately resolved on the computational grid, potentially increasing computational cost and memory requirements.

Secondly, the differentiability assumptions discussed above apply only within a fixed plasma topology. Plasma-boundary identification and masking operations remain inherently non-differentiable, and therefore the computed derivatives do not capture topology changes such as X-point creation or loss, strike-point transitions, or separatrix bifurcations. Near such transitions, the equilibrium response may become non-smooth and the resulting gradients ill-conditioned, even when the current profile satisfies the smoothness requirements discussed above. As shown in Section~\ref{sec:inverse}, however, the solver remains capable of handling such scenarios - although every optimised solution crossed from a limited to a diverted plasma, both inverse problems converged. This shows that, although additional care may be required around such points, piecewise-valid derivatives can be sufficient in practice. 

Thirdly, the current implementation of the time-evolving solver requires prescribed current-profile evolution and plasma resistivity. Future work will incorporate a self-consistent current-diffusion model, enabling simultaneous evolution of the equilibrium, current profile, and plasma resistivity and thereby providing a more complete framework for tokamak scenario design, optimisation, and control.

\textsc{\textsc{FreeGSNKE-JAX}} provides a foundation for applying modern differentiable scientific computing techniques to equilibrium reconstruction, uncertainty quantification, parameter inference, optimisation, and machine-learning-assisted control in magnetic-confinement fusion. By unifying free-boundary equilibrium physics with gradient-based optimisation and differentiation methods, it can enable new workflows for the design, analysis, and control of fusion plasmas that are difficult to realise using conventional equilibrium solvers.

\section*{Acknowledgements} 
This work was supported by the Fusion Computing Lab collaboration between UKAEA and the STFC Hartree Centre, and in part by the EPSRC Energy Programme under grant EP/W006839/1. 

For the purpose of open access, the author has applied a Creative Commons Attribution (CC BY) licence to any Author Accepted Manuscript version arising.

\section*{Data availability} 
\textsc{FreeGSNKE-JAX} is available under the LGPL-3.0 licence in the \texttt{freegsnke-jax} branch of the FreeGSNKE repository: \url{https://github.com/FusionComputingLab/freegsnke/tree/freegsnke-jax}.
The version used in this paper is tagged \texttt{freegsnke-jax-v0p1}.
The MAST-U data used in Figures 3 and 4 are available from the UKAEA Open Data Repository (doi:10.14468/26M5-EY02) under CC BY-NC-SA 4.0. Figures 3 and 4 are adaptations of this data set and are distributed under the same licence. The MAST-U data used in Figures 5 and 6 is not currently publicly available. 

\section*{Declaration of generative AI and AI-assisted technologies in the manuscript preparation process} During the preparation of this work, the authors used Microsoft Copilot as a coding assistant during the development of \textsc{FreeGSNKE-JAX} and to assist in drafting parts of the manuscript. Google Deep Review was also used to review the manuscript prior to submission. All AI-generated suggestions and content were reviewed and edited by the authors as necessary, and the authors take full responsibility for the content of the published work.

\appendix
\section{Modal reduction of the circuit equations} 
\label{app:modal_reduction} 
In this appendix, we detail how the reduced circuit equations presented in Section~\ref{sec:circ_eq} are obtained summarizing the procedure used by Amorisco \emph{et al.}~\cite{amorisco2024}. 

\subsection{Reduced-order circuit equations}
The conductor circuit equations are 
\begin{equation} 
\mathbf M_{mm}\dot{\mathbf I}_m + \mathbf R_{mm}\mathbf I_m + \mathbf M_{my}\dot{\mathbf I}_y = \mathbf V_m, 
\label{eq:full_circuit_appendix} 
\end{equation} 
where $\mathbf M_{mm}$ and $\mathbf R_{mm}$ are the conductor inductance and resistance matrices, $\mathbf M_{my}$ is the conductor-plasma mutual inductance matrix, and $\mathbf V_m\in\mathbb R^{N_m}$ contains the voltages applied to the active coils.
The conductor-current vector is partitioned as 
\begin{equation} 
\mathbf I_m = \begin{bmatrix} \mathbf I_a \\ \mathbf I_v \end{bmatrix}, 
\end{equation} where $\mathbf I_a\in\mathbb R^{N_a}$ contains the active-coil currents and $\mathbf I_v\in\mathbb R^{N_v}$ contains the passive-conductor (vessel) currents.

The passive-vessel subsystem is projected onto a reduced orthonormal basis obtained from the eigendecomposition 
\begin{equation} 
\mathbf R_{vv}^{1/2} \mathbf M_{vv}^{-1} \mathbf R_{vv}^{1/2} = \mathbf P_v \boldsymbol{\Lambda}_v\mathbf P_v^{-1}. 
\end{equation}
Let $\mathbf P_{v,r}\in\mathbb R^{N_v\times N_{v,r}}$ contain the retained vessel modes and define the transformation 
\begin{equation} 
\mathbf P = \begin{bmatrix} \mathbf I_{N_a} & 0 \\ 0 & \mathbf P_{v,r} \end{bmatrix}, \end{equation} 
where the active-coil currents are retained in their physical basis.
The reduced state is then simply
\begin{equation} 
\mathbf I_d= \mathbf P^{-1} \mathbf I_m.
\end{equation} 
Projecting the full circuit equations onto the reduced subspace gives 
\begin{equation} 
\mathbf M_{dd}\dot{\mathbf I}_d + \mathbf M_{dy}\dot{\mathbf I}_y + \mathbf R_{dd}\mathbf I_d = \mathbf V_d, 
\end{equation} with 
\begin{align} 
\mathbf M_{dd} &= \mathbf P^{-1}\mathbf R_{mm}^{-1}\mathbf M_{mm}\mathbf P, \\ 
\mathbf M_{dy} &= \mathbf P^{-1}\mathbf R_{mm}^{-1}\mathbf M_{my}, \\ 
\mathbf R_{dd} &= \mathbf P^{-1}\mathbf P, \\ 
\mathbf V_d &= \mathbf P^{-1}\mathbf R_{mm}^{-1}\mathbf V_m. 
\end{align}

\subsection{Plasma-current equation}
The lumped-parameter plasma current equation used is
\begin{equation} 
\hat{\mathbf I}_y^{T}\left( \mathbf M_{yy}\dot{\mathbf I}_y + \mathbf M_{ym}\dot{\mathbf I}_m + \mathbf R_{y,y} \mathbf I_y \right) = 0, 
\end{equation} 
where \(\mathbf M_{yy}\) is the plasma self-inductance matrix and \(\mathbf M_{ym}=\mathbf M_{my}^{T}\) is the plasma-conductor mutual-inductance matrix.  The normalized plasma-current  $\hat{\mathbf I}_y=\mathbf I_y/I_p$ is used to contract the plasma current system and the plasma resistance is modelled as
\begin{equation} 
\mathbf R_{yy} = \mathrm{diag} \left( \frac{2\pi r_i}{\Delta r \Delta z} \rho_p(t) \right). \end{equation}
where $r_i$ is the radial position of each plasma current cell and $\rho_p$ is the plasma resistivity.
Defining the effective plasma resistance as
\begin{equation} 
R_p = \hat{\mathbf I}_y^{T} \mathbf R_{yy} \hat{\mathbf I}_y,
\end{equation} 
substituting the reduced conductor representation and dividing by \(R_p\) gives 
\begin{equation} 
\mathbf M_{py}\dot{\mathbf I}_y + \mathbf M_{pd}\dot{\mathbf I}_d + I_p = 0, \label{eq:appendix_reduced_plasma} 
\end{equation} 
with \begin{equation} \mathbf M_{py} = \frac{\hat{\mathbf I}_y^{T}\mathbf M_{yy}} {R_p}, \qquad \mathbf M_{pd} = \frac{\hat{\mathbf I}_y^{T}\mathbf M_{dy}^T} {R_p}. 
\end{equation} 
In this representation, it is important to note that the matrices \(\mathbf M_{py}\) and \(\mathbf M_{pd}\) depend on the evolving plasma-current distribution and the plasma resistivity and are updated whenever the equilibrium solution or resistivity changes. 

\section{Efficient Jacobian assembly using adjoint methods}
\label{app:jac_adjoint}
The reduced formulation introduced in
Section~\ref{sec:reduced_formulation} may be interpreted as a
nonlinear Schur-complement reduction of the coupled
equilibrium-circuit system. The equilibrium variables
\(\boldsymbol{\psi}_p\) are eliminated through the implicit solution
operator

\begin{equation}
\boldsymbol{\psi}_p
=
\boldsymbol{\Phi}
\left(
\mathbf x
\right),
\qquad
\mathbf x
=
\begin{bmatrix}
\mathbf I_d \\
I_p
\end{bmatrix},
\end{equation}

which satisfies

\begin{equation}
\mathbf F_{\mathrm{GS}}
\left(
\boldsymbol{\Phi}(\mathbf x),
\mathbf x
\right)
=
\mathbf 0 .
\end{equation}
For clarity, \(\mathbf x\) denotes the reduced state vector at the new time level. Dependence on quantities from the previous time level and prescribed inputs has been omitted for brevity.
The Jacobian of the reduced residual may therefore be obtained
either by differentiating the reduced operator directly or by
forming the Schur complement of the monolithic Jacobian. Let the
Jacobian of the coupled residual

\begin{equation}
\mathbf F_{\mathrm{full}}
=
\begin{bmatrix}
\mathbf F_{\mathrm{GS}} \\
\mathbf F_{\mathbf{x}}
\end{bmatrix}
\end{equation}

be partitioned according to the equilibrium variables
\(\boldsymbol{\psi}_p\) and reduced circuit variables
\(\mathbf x\),

\begin{equation}
\frac{\partial \mathbf F_{\mathrm{full}}}
{\partial (\boldsymbol{\psi}_p,\mathbf x)}
=
\begin{bmatrix}
\mathbf J_{\psi\psi}
&
\mathbf J_{\psi x}
\\
\mathbf J_{x\psi}
&
\mathbf J_{xx}
\end{bmatrix}.
\end{equation}

Differentiating the equilibrium constraint yields

\begin{equation}
\frac{\partial \boldsymbol{\Phi}}
{\partial \mathbf x}
=
-
\mathbf J_{\psi\psi}^{-1}
\mathbf J_{\psi x},
\label{eq:dPhi_dx}
\end{equation}

and substitution into the linearisation of the reduced residual
gives

\begin{equation}
\mathbf J_{\mathrm{red}}
=
\mathbf J_{xx}
-
\mathbf J_{x\psi}
\mathbf J_{\psi\psi}^{-1}
\mathbf J_{\psi x},
\label{eq:schur_jacobian}
\end{equation}

which is the Schur complement of the equilibrium block.

A direct implementation of
Eq.~\eqref{eq:schur_jacobian}
would require explicit construction and inversion of

\begin{equation}
\mathbf J_{\psi\psi}
\in
\mathbb R^{N_rN_z\times N_rN_z},
\end{equation}

which is prohibitively expensive for realistic equilibrium
resolutions. Instead, \textsc{FreeGSNKE-JAX} evaluates the action of
\(\mathbf J_{\psi\psi}^{-1}\)
through adjoint solves. For a given row
\(\mathbf r_i\)
of
\(\mathbf J_{x\psi}\),
the adjoint variable
\(\boldsymbol{\lambda}_i\)
is obtained from

\begin{equation}
\mathbf J_{\psi\psi}^{T}
\boldsymbol{\lambda}_i
=
\mathbf r_i^{T}.
\label{eq:adjoint_equation}
\end{equation}

The matrix
\(\mathbf J_{\psi\psi}\)
is never formed explicitly. Instead, the action of
\(\mathbf J_{\psi\psi}^{T}\)
on a vector is evaluated using reverse-mode AD through a vector--Jacobian product (VJP), and the
adjoint system is solved using a matrix-free GMRES solver from the \textsc{Lineax} library \cite{lineax2023}.

Once
\(\boldsymbol{\lambda}_i\)
has been obtained, the corresponding row of the Schur-complement
term may be evaluated as

\begin{equation}
\mathbf r_i
\mathbf J_{\psi\psi}^{-1}
\mathbf J_{\psi x}
=
\boldsymbol{\lambda}_i^{T}
\mathbf J_{\psi x}.
\label{eq:adjoint_row}
\end{equation}

Again, the matrix \(\mathbf J_{\psi x}\) is not formed explicitly. Instead, \(\boldsymbol{\lambda}_i^{T}\mathbf J_{\psi x}\) is obtained by applying a VJP of \(\mathbf F_{\mathrm{GS}}\) with respect to the reduced state variables, using \(\boldsymbol{\lambda}_i\) as the cotangent vector.

Repeating this procedure for each row of
\(\mathbf J_{x\psi}\)
yields the full reduced Jacobian

\begin{equation}
\mathbf J_{\mathrm{red}}
=
\mathbf J_{xx}
-
\begin{bmatrix}
\boldsymbol{\lambda}_1^{T}\mathbf J_{\psi x}
\\
\boldsymbol{\lambda}_2^{T}\mathbf J_{\psi x}
\\
\vdots
\\
\boldsymbol{\lambda}_{N_d+1}^{T}\mathbf J_{\psi x}
\end{bmatrix}.
\end{equation}

Although the adjoint solves still require vectors of length \(N_rN_z\), the method avoids construction of the dense equilibrium Jacobian and therefore reduces memory requirements from quadratic to linear scaling with the number of equilibrium unknowns.

 \bibliographystyle{elsarticle-num} 
 \bibliography{cas-refs}






\end{document}